\PassOptionsToPackage{fleqn,tbtags}{mathtools}
\documentclass{lmcs}
\usepackage{mathtools}
\usepackage{amssymb}
\usepackage{dsfont}
\usepackage{graphicx}
\usepackage[all]{xy}
\theoremstyle{definition}

\newcommand{\id}{{\mathtt{{id}}}}

\newcommand{\D}{\mathbb{D}}

\DeclareMathOperator{\Permf}{Perm_{\rm f}}

\newcommand{\permfD}{\Permf(\D)}
\newcommand{\Pf}{\mathcal{P}_{\rm f}}
\newcommand{\Pfs}{\mathcal{P}_{\rm fs}}

\DeclareMathOperator{\supp}{supp}

\newcommand{\mov}{\operatorname{mov}}

\newcommand{\cl}[1]{#1/\mkern-5mu\sim_s}
\newcommand{\Sb}{\mathbf{Sb}}

\AtEndPreamble{
	\hypersetup{
		colorlinks=true,
		linkcolor=red,
		citecolor=red,
		urlcolor=red
	}
}

\title[Support and Order in Finitely Supported $M$-sets]{Support and Order in Finitely Supported $M$-sets over Monoids of Finite Substitutions}
\author[M. Haddadi]{M. Haddadi}[a]
\author[Kh. Keshvardoost]{Kh. Keshvardoost}[b]

\address{Faculty of Mathematics, Statistics and Computer Sciences, Semnan University, Semnan, Iran.}
\email{m.haddadi@semnan.ac.ir, haddadi\_1360@yahoo.com}

\address{Department of Mathematics, Velayat University, Iranshahr, Sistan and Baluchestan, Iran.}
\email{kh.keshvardoost@velayat.ac.ir, khadijeh.keshvardoost@gmail.com}
\begin{document}


\begin{abstract} 
We introduce a framework for finitely supported $M$-sets equipped with an equivariant partial order, where $M$ is a submonoid of the monoid $\mathbf{Sb}$ of finite substitutions; $\mathbf{Sb}$ is isomorphic to the submonoid of finite renamings fixing two distinguished atoms. We show that this representation preserves finite support and carries least finite supports, when they exist, to least finite supports. We study two compatibility conditions with the support-preorder, namely \emph{order-refines-support} (ORS) and \emph{support-refines-order} (SRO). The ambient ordered category and its ORS subcategory have all finite limits, whereas the SRO subcategory need not have binary products. We also characterize monomorphisms and epimorphisms in the  ordered category and its ORS subcategory, and show that the corresponding characterizations can fail in the SRO category. When $M$ is a group, we establish an adjunction between finitely supported $M$-sets and SRO ordered $M$-sets with support-preserving morphisms. This framework applies to various monoids and provides a foundation for nominal domain theory and logic.
\end{abstract}

	\maketitle
\section{Introduction}
Nominal sets, introduced by Gabbay and Pitts \cite{gabbay2002new}, provide a foundational framework for reasoning about systems with variable binding and name permutation. The central idea is that elements of a nominal set have a finite set of names on which they depend, called their \emph{support}. This notion has been successfully applied to various areas, including programming languages and type theory \cite{gabbay2002new, Urban2008}, logic through nominal logic \cite{pitts2003nominal}, the foundations of lambda calculus \cite{Barendregt1984}, and automata theory over infinite alphabets \cite{bojanczyk2014automata}. It has also led to generalizations such as nominal renaming sets
\cite{gabbay2008nominal}, where the permutation action is replaced by a
(possibly non-injective) renaming action, and to the study of substitution
within the nominal framework \cite{gabbay2009substitution}. There
are also recent related studies on fuzzy nominal sets and fresh graphs
\cite{razmara_fuzzy, pasbani2022fresh}.
	
In recent work, Hosseinabadi and Haddadi \cite{hosseinabadi2026support} studied the category of finitely supported $\mathbf{Cb}$-sets equipped with a support-preorder $\leq_s$, defined by
\[
x \leq_s y \iff \supp(x) \subseteq \supp(y).
\]
While this preorder is natural, it is not necessarily equivariant under the action of the monoid $\mathbf{Cb}$ of finite  cubical substitutions, leading to a rich but intricate category with surprising categorical properties. Earlier, Hosseinabadi, Haddadi, and Keshvardoost \cite{hosseinabadi2022nominal} had studied the same construction for nominal sets (where the action is by finite permutations), a setting in which the support-preorder is equivariant.

In this paper, we propose a natural and significant generalization. Instead of deriving a preorder solely from the support, we consider \emph{finitely supported $M$-sets} that already carry a partial order $\leq$ compatible with the monoid action, where $M$ is a submonoid of the monoid of finite substitutions on a countably infinite set of atoms $\D$, and $M$ satisfies the standing assumptions under which finitely supported $M$-actions admit least support. We then study how this order interacts with the support-preorder $\leq_s$. This approach has several advantages:

\begin{enumerate}
	\item It is \emph{more general}: it applies to any submonoid \(M\) of \(\mathbf{Sb}\), not just \(\mathbf{Cb}\) or \(\mathrm{Perm}_{\rm f}(\mathbb{D})\), provided the \(M\)-sets under consideration have least finite supports.
	\item It is \emph{more flexible}: the order \(\leq\) can be chosen according to the intended application (e.g., the information order in domain theory, or logical implication in modal logic).
	\item  It \emph{complements} previous frameworks: it provides a unified setting for studying the interaction between equivariant partial orders and support-preorders.
	\item It \emph{connects} to domain theory, where posets and directed completeness are fundamental.
\end{enumerate}
In this paper, we consider finitely supported \(M\)-sets with an equivariant partial order, where \(M\) is a submonoid of \(\mathbf{Sb}\). This setting allows both permutations and non-invertible substitutions. We first show that \(\mathbf{Sb}\) can be represented within the monoid of finite renamings by fixing two distinguished atoms; this representation preserves finite supportedness and least finite supports, up to relabelling of atoms. We also introduce a finite zigzag interpolation property (FZIP), a sufficient condition for the existence of least finite supports.

Two compatibility conditions are central to our investigation:
\begin{itemize}
	\item \emph{Order-refines-support} (ORS): \(x\leq y\implies x\leq_s y\);
	\item \emph{Support-refines-order} (SRO): \(x\leq_s y\implies x\leq y\).
\end{itemize}
The first says that the semantic order respects inclusion of supports; the second says that inclusion of supports implies the semantic order. The framework is motivated by the earlier theory of support-preordered nominal and \(\mathbf{Cb}\)-sets, but unlike that theory we do not, in general, require the support-preorder itself to be an equivariant partial order.

Section~2 develops the algebraic representation of finite substitutions and the least-finite-support theory. Section~3 introduces ordered finitely supported \(M\)-sets and the compatibility conditions. Section~4 studies directedness and downsets. Section~5 establishes finite-limit results, investigates monomorphisms and epimorphisms, and, for groups, constructs an adjunction with support-preserving morphisms. Section~6 concludes with directions for further research.

\section{Preliminaries}
Throughout this paper, we assume that $\D$ is a fixed, countably infinite set, disjoint from $\mathsf{2} = \{\mathsf{0},\mathsf{1}\}$, whose elements are called \emph{atomic names} (or \emph{atoms}). In this section, we recall the necessary foundational concepts and fix the notation used throughout the paper.

\subsection{$M$-Sets}

Let $M$ be a monoid with identity element $e$. We recall the basic notions of
$M$-sets and their morphisms; for further background, we refer the reader to
\cite{klip2000monoids}.
\begin{defi}\label{def:mset and equivariant}
\begin{enumerate}
	\item[(1)] 
	An \emph{$M$-set} (or \emph{left $M$-set}) is a set $X$ equipped with a map
	\[
	M \times X \to X, \quad (m,x) \mapsto m x,
	\]
	called an \emph{action} of $M$ on $X$, satisfying
	 $e x = x$ for all $x \in X$ (unitality), and 	 
		 $m(m' x) = (mm') x$ for all $m,m' \in M$ and $x \in X$ (associativity).

	\item [(2)] An element $x \in X$ is called \emph{fixed} (or \emph{equivariant}) if $mx =~x, \quad \text{for all } m \in~M$. 
The set of all fixed elements of $X$ is denoted by $\mathrm{Fix}(X)$.\medskip

\item [(3)] The $M$-set $X$ is said to have a \emph{discrete action} if every element of $X$ is fixed; i.e., $X = \mathrm{Fix}(X)$.\medskip

\sloppy\item [(4)] A subset $Y \subseteq X$ is called an \emph{equivariant subset} (or $M$-\emph{subset}) if $my \in~Y, \quad \text{for all } m \in M, y \in Y$. The subset $\mathrm{Fix}(X)$ is always an equivariant subset of $X$.\medskip

\item [(5)] The $M$-set $X$ is called \emph{cyclic} if there exists an element $x \in X$ such that $X = Mx = \{m x \mid m \in M\}$.\medskip

\item [(6)] An equivalence relation $\rho$ on $X$ is called a \emph{congruence relation} if $	x \rho x'$ implies $mx \rho mx',$
for all $x, x' \in X$ and $m \in M$. The set of all congruences on $X$ is denoted by $\mathsf{Con}(X)$.\medskip

\item [(7)] 	Given two $M$-sets $X$ and $Y$, an \emph{$M$-equivariant map} is a map $f:X \to Y$ satisfying $	f(m x) = m f(x)$ 
	for all $m \in M$ and $x \in X$.
\end{enumerate}
\end{defi}

The category of $M$-sets with $M$-equivariant maps is denoted by $M\text{-}\mathbf{Set}$.

\subsection{Finite Support}

From now on, let \(\mathsf{2}=\{\mathsf{0},\mathsf{1}\}\) be a two-element set of
Boolean constants, and let  $M$ be a submonoid of the monoid
\[
\mathbf{Sb} := \left\{ \sigma: \D \to\D \cup \mathsf{2}  \mid \sigma(d) \neq d \text{ for only finitely many } d \in \D \right\},
\]
introduced in \cite{pitts2015nominal}. The monoid operation is given by composition
\[
\sigma \sigma' = \widehat{\sigma} \circ \sigma',
\]
where $\widehat{\sigma}: \D \cup \mathsf{2} \to \D \cup \mathsf{2}$ is the extension of $\sigma$ defined by
\[
\widehat{\sigma}(x) =
\begin{cases}
	\sigma(x) & \text{if } x \in \D,\\
	x & \text{if } x \in \mathsf{2}.
\end{cases}
\]
 The inclusion map $\iota:\D\to \D\cup \mathsf{2} $ is the unit. For each $\sigma \in \mathbf{Sb}$, let
\[
\mov(\sigma) := \{ d \in \D \mid \sigma(d) \neq d \},
\]
which is finite by definition. We refer to $\mathbf{Sb}$ as the \emph{monoid of finite substitutions}.

In the following example, we list the main monoids (groups or semigroups) of interest in nominal techniques, each of which can be viewed as a submonoid of $\mathbf{Sb}$.
\begin{exa}\label{exm:of_monoids}
	\begin{enumerate}
		\item \textbf{The permutation group \cite{pitts2013nominal}:}
		The group of finitary permutations on $\D$ is denoted by $\operatorname{Perm}_{\rm f}(\D)$ and defined as
		\[
		\permfD		=
		\left\{
		\pi: \D \to \D
		\;\middle|\;
		\begin{array}{l}
			\pi \text{ is a bijection and the set}\mov(\pi) \text{ is finite}
		\end{array}
		\right\}.
		\]

		\item \textbf{Finite renamings \cite{gabbay2008nominal}:}
		The monoid of finite renamings of atoms is denoted by \[\mathbf{Fin}=\{\sigma: \D \to \D\mid\mov(\sigma)\text{ is finite}\}.\] 
		In contrast with $\operatorname{Perm}_{\rm f}(\D)$, finite renamings are not required to be injective.

		\item \textbf{The monoid $\mathbf{Cb}$ \cite{pitts2015nominal}:}
		The monoid $\mathbf{Cb}$ is defined as
		\[
		\mathbf{Cb} = \left\{ \sigma: \D \to \D \cup \mathsf{2} \;\middle|\; 
		\begin{array}{l}
			\mov(\sigma) \text{ is finite, and} \\
			\sigma(d_1) = \sigma(d_2) \notin \mathsf{2} \implies d_1 = d_2
		\end{array}
		\right\}.
		\]
		We denote the finite set $\{d \in \D \mid \sigma(d) \in \mathsf{2}\}$ by $D_{\sigma}$. 
		
		\item \textbf{The monoid $\mathbf{GroundSub}$ \cite{pitts2015nominal}:}
		The monoid $\mathbf{GroundSub}$ is the submonoid of $\mathbf{Sb}$ defined by
		\[
		\mathbf{GroundSub} = \left\{ \sigma: \D \to \D \cup \mathsf{2} \;\middle|\; 
		\begin{array}{l}
			\mov(\sigma) \text{ is finite, and} \\
			\sigma(d) \in \mathsf{2} \text{ for every } d \in \mov(\sigma)
		\end{array}
		\right\}.
		\]
	\sloppy	Equivalently, it consists of all finite substitutions that send finitely many atoms to Boolean values and fix all other atoms. Such substitutions are usually written as
		$\sigma = (\mathsf{b}_1 / d_1) \cdots (\mathsf{b}_k / d_k),$ 
		where each \(\mathsf{b}_i \in \mathsf{2}\) and \(\mov(\sigma) =~\{d_1, \dots, d_k\}\).
		
		\item  \textbf{Submonoids of $\mathbf{GroundSub}$:}
For $\mathsf{b}\in\mathsf{2}$, put
\[
\mathbf{GroundSub}_{\mathsf{b}}=
\{\delta\in\mathbf{GroundSub}\mid\delta(d)=\mathsf{b}
\text{ for all }d\in\mov(\delta)\}.
\]
Both classes are submonoids, since they contain the identity and composition preserves the indicated constant.
\end{enumerate}
\end{exa}

\begin{nota}\label{note:m*}
For every $m\in\mathbf{Sb}$ and $A\subseteq\D$, write $m_*A=\{m(a)\mid a\in A\}\cap\D$.
Since $(mn)_*A=m_*(n_*A)$ and $e_*A=A$, this defines an action on the power set $\mathcal{P}(\D)$, which restricts to the set $\Pf(\D)$ of finite subsets of $\D$.
\end{nota}

\begin{prop}\label{prop:S_ab}
		
With $\mathbf{Fin}$ and $\mathbf{Sb}$ as in Example~{\rm\ref{exm:of_monoids}}, fix distinct
atoms $a,b\in\D$ and let $S_{a,b}=\{f\in\mathbf{Fin} \mid f(a)=a,\ f(b)=b\}$.
Then $S_{a,b}$ is a submonoid of $\mathbf{Fin}$, and $S_{a,b}\cong\mathbf{Sb}$.
\end{prop}
\begin{proof}
Clearly $S_{a,b}$ is closed under composition and contains $\mathrm{id}_{\D}$, and finite
movement is preserved. Hence $S_{a,b}$ is a submonoid of $\mathbf{Fin}$.

 Choose a bijection $h:\D\to\D\setminus\{a,b\}$ and extend it to a bijection $H:\D\cup\mathsf{2}\to\D$ by $H(\mathsf{0})=a$ and $H(\mathsf{1})=b$. Define
 \[
 \Phi:\mathbf{Sb}\longrightarrow S_{a,b},\qquad
 \Phi(\sigma)=H\circ\widehat{\sigma}\circ H^{-1}.
 \]
 Since $\widehat{\sigma}$ fixes $\mathsf{2}$ and has finite movement, so does
 $\Phi(\sigma)$; moreover $\Phi(\sigma)(a)=H(\widehat{\sigma}(\mathsf{0}))=H(\mathsf{0})=a$
 and likewise $\Phi(\sigma)(b)=b$. Hence $\Phi(\sigma)\in S_{a,b}$.
 Since $\widehat{\sigma\tau}=\widehat{\sigma}\circ\widehat{\tau}$, we have
 $\Phi(\sigma\tau)=\Phi(\sigma)\circ\Phi(\tau)$, and $\Phi(\iota)=\id_{\D}$. So, $\Phi$ is a homomorphism between monoids.
  Suppose $\Phi(\sigma)=\Phi(\sigma')$. Then
 $H\circ\widehat{\sigma}\circ H^{-1}=H\circ\widehat{\sigma}'\circ H^{-1}$ as endomaps of
 $\D$. Composing with $H^{-1}$ on the left and $H$ on the right gives
 $\widehat{\sigma}=\widehat{\sigma}'$. Restricting to $\D$ yields $\sigma=\sigma'$. Hence
 $\Phi$ is injective. 
 For every $f\in S_{a,b}$, consider $\sigma:=(H^{-1}\circ f\circ H)|_{\D}\in\mathbf{Sb}$.
Then  $\Phi(\sigma)=H\circ(H^{-1}\circ f\circ H)\circ H^{-1}=f$.
 Thus $\Phi$ is surjective. Hence $\Phi$ is an isomorphism and $S_{a,b}\cong\mathbf{Sb}$.
\end{proof}

\begin{cor}
	The inclusions $S_{a,b}\subsetneq\mathbf{Fin}\subsetneq\mathbf{Sb}$ are strict.
\end{cor}
\begin{proof}
	A transposition moving $a$ lies in $\mathbf{Fin}$ but not in $S_{a,b}$, so
	$S_{a,b}\subsetneq\mathbf{Fin}$. The map sending a single atom $d$ to $\mathsf{0}$
	and fixing all other atoms lies in $\mathbf{Sb}$ but not in $\mathbf{Fin}$, so
	$\mathbf{Fin}\subsetneq\mathbf{Sb}$.
\end{proof}

The following definition captures the notion of a set of atoms that completely determines the behavior of an element under the action.
\begin{defi}\cite[Def. 7]{gabbay2008nominal}\label{def:support}
	Let $X$ be an $M$-set. A subset $A \subseteq \D$ is said to be a  \emph{support} of an element $x \in X$ if for all $m, n \in M$,
	\[
	m|_A = n|_A \implies m x = n x.
	\]
	
	An element $x \in X$ is called \emph{finitely supported} if it has a finite support. 
	
	An $M$-set $X$ is \emph{finitely supported} if every element of $X$ has a finite support.
	
	We say that the finitely supported $M$-set $X$ \emph{admits least finite supports} if every $x\in X$ has a least finite support, i.e.\ a finite support contained in
		every other finite support of $x$. When it exists, this support is unique and is
		denoted by $\supp x$.
\end{defi}

\begin{defi}\label{def:uniformly_supported}
	An $M$-set $X$ is \emph{uniformly supported} if there is a finite subset $S \subseteq \D$ such that $S$ supports every $x \in X$. We call such an $S$ a \emph{uniform support} of $X$.
\end{defi}

Let $M\leq\mathbf{Sb}$, put $N=\Phi(M)\leq S_{a,b}$ (with $\Phi$ as in
Proposition~\ref{prop:S_ab}), and let $X$ be an $M$-set. Equip the same
underlying set with the $N$-action
\[
\Phi(m)\cdot x := m x \qquad (m\in M,\ x\in X).
\]
Recall that $H:\D\cup\mathsf{2}\to\D$ is the bijection extending
$h:\D\to\D\setminus\{a,b\}$, with $H(\mathsf{0})=a$ and $H(\mathsf{1})=b$.

\begin{prop}\label{prop:transport-support}
With the above in mind, let $M\leq\mathbf{Sb}$, $X$ an $M$-set, and $x\in X$. Then, for every finite $T\subseteq\D$, the set $T$ supports $x$ with respect
to the $N$-action if and only if $h^{-1}\bigl(T\setminus\{a,b\}\bigr)$ supports
$x$ with respect to the $M$-action.
Indeed, finite support is preserved in both directions, and if either of
$\supp_M(x)$, $\supp_N(x)$ exists, then both exist and
$\supp_N(x)=h\bigl(\supp_M(x)\bigr)$.
\end{prop}
\begin{proof}
We first establish the following key computation. 
	For $m,n\in M$ and $d\in\D$, we have
	\[
	\Phi(m)\bigl(h(d)\bigr)=\Phi(n)\bigl(h(d)\bigr)
	\iff
	H\bigl(\widehat{m}(d)\bigr)=H\bigl(\widehat{n}(d)\bigr),
	\]
	using $\Phi(m)=H\circ\widehat{m}\circ H^{-1}$, and the latter holds if and only if
	$m(d)=n(d)$, since $H$ is injective. Thus
	\[
	\Phi(m)\bigl(h(d)\bigr)=\Phi(n)\bigl(h(d)\bigr)
	\iff
	m(d)=n(d).
	\tag{$\ast$}
	\]
	Moreover, every $\Phi(m)$ fixes $a$ and $b$, because $\widehat{m}$ fixes
	$\mathsf{0}$ and $\mathsf{1}$ while $H(\mathsf{0})=a$ and $H(\mathsf{1})=b$.
	
	Now let $T\subseteq\D$ be finite and $m,n\in M$. Since $\Phi(n)$ and $\Phi(m)$
	fixe $a$ and $b$, the maps $\Phi(m)$ and $\Phi(n)$ agree on $T$ if and only
	if they agree on $T\setminus\{a,b\}$. The latter set is contained in the image
	of $h$, so by $(\ast)$ agreement of $\Phi(m)$ and $\Phi(n)$ on
	$T\setminus\{a,b\}$ is equivalent to agreement of $m$ and $n$ on
	$h^{-1}\bigl(T\setminus\{a,b\}\bigr)$. Hence $T$ supports $x$ with respect to
	the $N$-action if and only if $h^{-1}\bigl(T\setminus\{a,b\}\bigr)$ supports
	$x$ with respect to the $M$-action.
	
	Consequently, since $h$ and $h^{-1}$ carry finite sets
	to finite sets, the equivalence above shows that $x$ has a finite $N$-support
	if and only if it has a finite $M$-support.
	
 Suppose $S$ is the least finite $M$-support of $x$.
	Then $h(S)$ is finite and disjoint from $\{a,b\}$, so by the equivalence
	(applied to $T=h(S)$, for which $T\setminus\{a,b\}=T$) it is a finite
	$N$-support of $x$. Now let $T$ be any finite $N$-support of $x$. By the
	equivalence, $h^{-1}\bigl(T\setminus\{a,b\}\bigr)$ is a finite $M$-support of
	$x$, hence $S\subseteq h^{-1}\bigl(T\setminus\{a,b\}\bigr)$, and therefore
	$h(S)\subseteq T\setminus\{a,b\}\subseteq T$. Thus $h(S)$ is contained in
	every finite $N$-support of $x$, i.e.\ $h(S)=\supp_N(x)$; in particular
	$\supp_N(x)$ exists and equals $h\bigl(\supp_M(x)\bigr)$.
	Conversely, suppose $T$ is the least finite $N$-support of $x$. Then $T$
	contains neither $a$ nor $b$: indeed, if $c\in T\cap\{a,b\}$, then, since every
	$\Phi(m)$ fixes $c$, agreement on $T\setminus\{c\}$ already forces agreement
	on $T$, so $T\setminus\{c\}$ is a smaller finite $N$-support, contradicting
	minimality. Hence $T\setminus\{a,b\}=T$, and by the equivalence $h^{-1}(T)$ is
	a finite $M$-support of $x$. If $S$ is any finite $M$-support of $x$, then
	$h(S)$ is a finite $N$-support of $x$ (as above), so $T\subseteq h(S)$, and
	applying $h^{-1}$ gives $h^{-1}(T)\subseteq S$. Thus $h^{-1}(T)$ is contained
	in every finite $M$-support of $x$, i.e.\ $h^{-1}(T)=\supp_M(x)$. Therefore
	both least supports exist and $\supp_N(x)=h\bigl(\supp_M(x)\bigr)$.
\end{proof}

	\begin{rem}
		Transport along $\Phi$ and its inverse gives mutually inverse isomorphisms of the corresponding categories of finitely supported actions. It preserves equivariant orders, support inclusion, support-preserving maps, ORS and SRO, since the underlying sets, maps and orders are unchanged and $h$ preserves and reflects inclusion. Thus arbitrary submonoids of $\mathbf{Sb}$ may be represented by submonoids of $\mathbf{Fin}$ fixing two distinguished atoms; the converse transport recovers the original support structure. In particular, every least finite support for a transported action is contained in $\D\setminus\{a,b\}$. If $M$ contains all finitary permutations of the original atoms, then $\Phi(M)$ contains all finitary permutations fixing $a,b$; arguments using fresh atoms and transpositions may therefore be transported to $\D\setminus\{a,b\}$. We retain the notation $\mathbf{Sb}$ below to keep the two constants distinct from the original atoms.
\end{rem}

\begin{exa}\label{exm:fs_Msets}
Let $M\leq\mathbf{Fin}$. The following sets carry the indicated natural actions; the supports displayed below need not be least for an arbitrary $M$.
\begin{enumerate}
\item The set of atoms $\D$, with the action $ma=m(a)$. The singleton $\{a\}$ supports $a$.
\item The $n$-fold Cartesian power $\D^n$, with the componentwise action. The set $\{a_1,\ldots,a_n\}$ supports $(a_1,\ldots,a_n)\in \D^n$.
\item Assume additionally that $M\leq\Permf(\D)$. The set
\[
\D^{(n)}=\{(a_1,\ldots,a_n)\in\D^n:a_i\neq a_j\text{ if }i\neq j\}
\]
is closed under the componentwise action, and $\{a_1,\ldots,a_n\}$ supports $(a_1,\ldots,a_n)$. For the full permutation group these supports are least finite supports.

\item The finitely supported elements of $\mathcal P(\D)$, denoted by $\Pfs(\D)$,  under the direct-image action $mA=\{m(a)\mid a\in A\}$. If $S$ supports $A$, then $mS$ supports $mA$: agreement of $u,v$ on $mS$ implies agreement of $um,vm$ on $S$, hence $u(mA)=v(mA)$. Thus this is an $M$-subset.
\item The set of finite subsets of $\D$, denoted by $\Pf(\D)$, with the same direct-image action. Every finite subset $A$ supports itself.
\end{enumerate}
For arbitrary $M\leq\mathbf{Sb}$, analogues of (1), (2), (4) and (5) are obtained on $\D\cup\mathsf{2}$ and its corresponding powers, using the extended maps $\widehat m$. Alternatively, on subsets of $\D$ one may use the action $m_*$ given in Note~\ref{note:m*}. The representation of Proposition~\ref{prop:S_ab} identifies the extended atom action with the natural action of $\Phi(M)$ on $\D$; Proposition~\ref{prop:transport-support} describes the corresponding supports.
\end{exa}
In general, finitely supported $M$-sets do not necessarily have least finite supports (see Example~\ref{sn has no least support}). However, for certain monoids such as $\mathbf{Fin}$ and $\Permf(\D)$,  every element of every finitely supported action admits a least finite support. To address the general case, we introduce a property (see Definition~\ref{def:FIPz}) under which every finitely supported $M$-set is guaranteed to admit least finite supports.

\begin{exa}\label{sn has no least support}
	Let $B=\{a_1,\dots,a_n\}\subseteq \D$ be a finite set with $n\ge 2$, and consider the subgroup $S_B=\{\pi\in \Permf(\D) : \mov (\pi)\subseteq B\}\leq \Permf(\D)$.
	Equip the set of atoms $\D$ with the evaluation action of $S_B$ given by:
	\[
	\cdot : S_B\times \D\to \D,\qquad (\pi,a)\mapsto \pi(a).
	\]
	Then $\D$ is a finitely supported $S_B$-set obtained by restricting the natural action of $\Permf(\D)$ on atoms; indeed, $B$ is a finite support for every atom in $\D$. We claim, however, that this $S_B$-set does not admit a least finite support. To see this, consider the atom $a_1$. Clearly, $\{a_1\}$ is a support of $a_1$. Also, $B\setminus \{a_1\}=\{a_2,\dots,a_n\}$ is a support of $a_1$. Indeed, if $\pi_1,\pi_2\in S_B$ with $\pi_1|_{B\setminus \{a_1\}}=\pi_2|_{B\setminus \{a_1\}}$, then since $\pi_1$ and $\pi_2$ are permutations of $B$ and agree on $B\setminus\{a_1\}$, their images of $a_1$ must both equal the unique element of $B$ outside the common image of $B\setminus\{a_1\}$. Hence $\pi_1(a_1)=\pi_2(a_1)$.

	But $a_1$ has no least finite support. Indeed, since the supports $\{a_1\}$ and $\{a_2,\dots,a_n\}$ are disjoint,  any least finite support would have to be contained in their intersection, namely the empty set $\varnothing$. However, $\varnothing$ is not a support of $a_1$. This is because the transposition $(a_1\,a_2)\in S_B$ satisfies $(a_1\,a_2)|_\varnothing=\id|_\varnothing$, but $(a_1\,a_2)(a_1)=a_2\neq a_1=\id(a_1)$.
	
	Therefore, although $\D$ is finitely supported as an $S_B$-set, it does not have a least support.
\end{exa}

 \begin{defi}\label{def:FIPz}
A submonoid $M\leq\mathbf{Sb}$ satisfies the \emph{finite zigzag interpolation property} (FZIP) if, for every pair of finite subsets $A,B\subseteq\D$ and every $m,n\in M$ with $m|_{A\cap B}=n|_{A\cap B}$, there is a finite sequence $m=m_0,m_1,\ldots,m_k=n$ in $M$ such that for each $0\leq i<k$, either
\[
m_i|_A=m_{i+1}|_A\quad\text{or}\quad m_i|_B=m_{i+1}|_B.
\]
We call such a sequence a \emph{finite zigzag from $m$ to $n$} (with respect to
$A$ and $B$).
\end{defi}

 \begin{lem}\label{lem:T1capT2}
Let $M\leq\mathbf{Sb}$ satisfy FZIP and let $X$ be an $M$-set. If $T_1,T_2$ are finite supports of $x\in X$, then $T_1\cap T_2$ supports $x$.
\end{lem}
 \begin{proof}
Suppose $m,n\in M$ agree on $T_1\cap T_2$. By FZIP choose $m=m_0,\ldots,m_k=n$ with consecutive elements agreeing on $T_1$ or $T_2$. Since both sets support $x$, we have $m_i x=m_{i+1}x$ for each $i$. Therefore $mx=nx$, as required.
\end{proof}

\begin{thm}\label{theo:least supp}
 Let $M\leq\mathbf{Sb}$ satisfy FZIP and  $X$ be a finitely supported $M$-set. Then every element of $X$ has a least finite support.

\end{thm}

\begin{proof}
Let $X$ be a finitely supported $M$-set, where $M$ satisfies FZIP, and let $x \in X$, consider the set of all finite supports of $x$:
\[
\mathcal{A} = \{T \subseteq \D \mid T \text{ is a finite support of } x\}.
\]
	Since $X$ is finitely supported, $\mathcal{A}$ is nonempty. Choose a finite support $S_0 \in \mathcal{A}$ and define
	$S:=\bigcap_{T \in \mathcal{A}} T$.
	Then $S \subseteq S_0$, so $S$ is finite.
	
	We claim that $S$ is a support of $x$. By Lemma~\ref{lem:T1capT2}, it suffices to show that $S$ can be expressed as the intersection of finitely many finite supports of $x$. If $S = S_0$, there is nothing to prove. Otherwise, for each $a \in S_0 \setminus S$, since $a \notin \bigcap_{T \in \mathcal{A}} T$, there exists $T_a \in \mathcal{A}$ such that $a \notin T_a$. As $S_0 \setminus S$ is finite, the collection $\{T_a \mid a \in S_0 \setminus S\}$ is finite, and $	S = S_0 \cap \bigcap_{a \in S_0 \setminus S} T_a$. Hence, by Lemma \ref{lem:T1capT2}, $S$ is a finite support of $x$. 	
	Since $S$ is contained in every finite support of $x$ by definition, $S$ is the least finite support of $x$. As $x$ was arbitrary, the result follows.
\end{proof}

\begin{nota}
 Whenever $x$ admits a least finite support, we denote it by $\supp_X(x)$, or simply $\supp(x)$ when the ambient action is clear. Theorem~\ref{theo:least supp} guarantees its existence for finitely supported actions when $M$ satisfies FZIP.
\end{nota}

\begin{thm} \label{the:least support=fzio}
Let $M\leq Sb$. The following conditions are equivalent.
\begin{enumerate}
\item $M$ satisfies FZIP.
\item In every $M$-set, the intersection of any two finite supports of an element is again a support of that element.
\item Every finitely supported $M$-set admits least finite supports.
\end{enumerate}
\end{thm}
\begin{proof}
(1)$\Rightarrow$(2) Follows from Lemma \ref{lem:T1capT2}.

 (2)$\Rightarrow$(3) Follows by the same argument as in the proof of
 Theorem~\ref{theo:least supp}.

(3)$\Rightarrow$(1) Suppose FZIP fails. Then there exist finite
$A,B\subseteq\D$ and $m,n\in M$ with $m|_{A\cap B}=n|_{A\cap B}$ such that
there is no finite zigzag from $m$ to $n$ with respect to $A$ and $B$.
Let $\rho$ be the least left congruence on $M$ containing the left congruences
\[
\sigma\sim_A\delta\iff\sigma|_A=\delta|_A,
\qquad
\sigma\sim_B\delta\iff\sigma|_B=\delta|_B.
\]
Equivalently, $\sigma\,\rho\,\delta$ holds precisely when there is a finite
zigzag from $\sigma$ to $\delta$ with respect to $A$ and $B$. Let $X=M/\rho$
be the left $M$-set with the action $\sigma\cdot(\delta/\rho)=~(\sigma\delta)/\rho$,
and put $x=\iota/\rho$.

Since agreement on $A$ or $B$ implies $\rho$-equivalence, both $A$ and $B$
support $x$. Every element of $X$ has the form $\sigma\cdot x=(\sigma \iota)/\rho
=\sigma/\rho$, which is supported by the finite set $\sigma(A)\cap \mathbb{D}$ by support
transport; hence $X$ is finitely supported. By (3), $x$ has a least finite
support $\supp(x)\subseteq A\cap B$. Since $m$ and $n$ agree on $A\cap B$,
they agree on $\supp(x)$, so $m\cdot x=n\cdot x$, i.e.\ $m/\rho=n/\rho$, hence
$m\,\rho\,n$. By the description of $\rho$ above, there is a finite zigzag from
$m$ to $n$ with respect to $A$ and $B$, contradicting the hypothesis. Hence
FZIP holds.
\end{proof}

\begin{prop}\label{rem:FIP_examples}
The monoids $\Permf(\D)$, $\mathbf{Fin}$, $\mathbf{Cb}$, $\mathbf{Sb}$, $\mathbf{GroundSub}$ and $\mathbf{GroundSub}_{\mathsf{b}}$ satisfy FZIP. Moreover, for $M\leq\mathbf{Sb}$, $M$ satisfies FZIP if and only if $\Phi(M)$ does.
\end{prop}

\begin{proof}
Let $A,B\subseteq\D$ be finite and let $m,n\in M$ satisfy
$m|_{A\cap B}=n|_{A\cap B}$.
			
If $M\in\{\mathbf{Fin},\mathbf{Sb},\mathbf{GroundSub},
\mathbf{GroundSub}_{\mathsf{b}}\}$, define
\[
u:\D\to\D\cup\mathsf{2},\qquad
u(d)=
\begin{cases}
	m(d), & d\in A,\\
	n(d), & d\in B,\\
	d, & d\notin A\cup B.
\end{cases}
\]
Since $m|_{A\cap B}=n|_{A\cap B}$, $u$ is well defined.  Moreover $m|_A=u|_A$ and $u|_B=n|_B$, so $m,u,n$ is a finite
zigzag from $m$ to $n$.
			
If $M\in\{\Permf(\D),\mathbf{Cb}\}$, choose pairwise distinct fresh atoms \[ c_d\in \D\setminus (A\cup B\cup m(A)\cup n(A)\cup n(B)) \] for all $d\in B\setminus A$. Define two partial maps $u_0,v_0:A\cup B\longrightarrow D\cup \mathsf{2}$ by \[ u_0(d)= \begin{cases} m(d), & d\in A,\\ c_d, & d\in B\setminus A, \end{cases} \qquad v_0(d)= \begin{cases} n(d), & d\in A,\\ c_d, & d\in B\setminus A. \end{cases} \] If $M=\Permf(\D)$, then both $u_0$ and $v_0$ are injective partial maps from $\D$ to $\D$. Since their domains are finite, by the homogeneity property of $\Permf(\D)$, \cite[Lemma 1.14]{pitts2013nominal}, they extend to finitary permutations $u,v\in\Permf(\D)$, respectively. If $M=\mathbf{Cb}$, then both $u_0$ and $v_0$ satisfy the injectivity condition on atom-valued images. Hence, by the homogeneity property of $\mathbf{Cb}$ \cite[Lemma 2.8]{pitts2015nominal}, they extend to finite substitutions $u,v\in\mathbf{Cb}$, respectively. In either case, since $m$ and $n$ agree on $A\cap B$, we have \[ m|_A=u|_A,\qquad u|_B=v|_B,\qquad v|_A=n|_A. \] Therefore, $m,u,v,n$ is a finite zigzag from $m$ to $n$ with respect to $A$ and $B$.
			
Finally, applying $(\ast)$ from the proof of
Proposition~\ref{prop:transport-support} pointwise to the elements of $T$ gives
$\Phi(m)|_T=\Phi(n)|_T \text{ if and only if }		m|_{h^{-1}(T\setminus\{a,b\})}=n|_{h^{-1}(T\setminus\{a,b\})}$, 
for every finite $T\subseteq\D$. The map $T\mapsto h^{-1}(T\setminus\{a,b\})$
preserves intersections and is surjective onto finite subsets of $\D$, so
finite zigzags transport in either direction between $M$ and $\Phi(M)$. Hence
$M$ satisfies FZIP if and only if $\Phi(M)$ does.
\end{proof}

\begin{thm}\label{theo:supp properties}
Let $M\leq\mathbf{Sb}$ and let $X$ be a finitely supported $M$-set admitting least finite supports. Then:
\begin{enumerate}
\item the support map $\supp_X:X\to\Pf(\D)$ is well-defined;
\item if $A$ is a finite support of $x$, then $m_*A$ supports $mx$ for every $m\in M$. In particular, $\supp(mx)\subseteq m_*\supp(x)$;
\item $x$ is fixed if and only if $\supp(x)=\varnothing$.
\end{enumerate}
\end{thm}
\begin{proof}
(1) Follows from the hypothesis, which holds in particular under FZIP. 

(2) Suppose $u,v\in M$ agree on $m_*A$. For each $d\in A$, if $m(d)$ is an atom, then $u(m(d))=v(m(d))$; if it is a Boolean constant, the extensions of both maps fix it. Thus $um$ and $vm$ agree on $A$, so $u(mx)=(um)x=(vm)x=v(mx)$. This proves the support assertion and the inclusion by leastness. This argument does not require least finite supports for the first assertion of (2). 

(3) the empty set $\varnothing$ supports $x$ precisely when $mx=nx$ for all $m,n\in M$, equivalently $mx=x$ for every $m$ by taking $n=e$.
\end{proof}

\begin{lem}\label{lem:relation of supp and f}
Let $f: X \to Y$ be an $M$-equivariant map between finitely supported $M$-sets. Then:
\begin{enumerate}
	\item every support of $x \in X$ is also a support of $f(x)$.
	\item if least finite supports exist, then $\supp(f(x)) \subseteq \supp(x)$ for all $x \in X$.
	\item  if least finite supports exist and $f$ is injective, then $\supp( f(x))= \supp(x)$ for all $x \in X$.
\end{enumerate}
\end{lem}
\begin{proof}
		(1)  Let $S\subseteq \D$ be a support of $x\in X$, and let $m,n\in M$ with $m|_S=n|_S$. Since $S$ supports $x$, we have $mx=nx$. By $M$-equivariance of $f$,
	\[
	mf(x)=f(mx)=f(nx)=nf(x).
	\]
	Thus $S$ is a support of $f(x)$.
	
(2)  By part (1), $\supp(x)$ is a support of $f(x)$. Since least finite supports exist in $Y$, we have $\supp(f(x)) \subseteq \supp(x)$.
	
	(3)  By part (2), it suffices to prove the reverse inclusion $\supp(x)\subseteq \supp(f(x))$. To see this,  we show that $\supp(f(x))$ is a finite support of $x$. Indeed,  for any $m,n\in M$ with $m|_{\supp(f(x))}=n|_{\supp(f(x))}$, we have $mf(x)=nf(x)$. By equivariance, $	f(mx)=f(nx)$.	Since $f$ is injective, it follows that $mx=nx$. Hence $\supp(f(x))$ is a finite support of $x$. As $\supp(x)$ is the least finite support of $x$, we get
	$\supp(x)\subseteq \supp(f(x))$. \qedhere
	\end{proof}

\begin{defi}\label{def:leq_s}
\sloppy Let $X$ and $Y$ be finitely supported $M$-sets admitting least finite supports. An $M$-equivariant map
$f:X\to Y$
is called \emph{support-preserving} if
$\supp(f(x))=~\supp(x)$ 
for every $x\in X$.
\end{defi}

\begin{defi}\label{def:support-preorder}
Let $X$ be a finitely supported $M$-set admitting least finite supports.
The \emph{support-preorder} $\leq_s$ on $X$ is defined by
	\[
	x \leq_s y \iff \supp(x) \subseteq \supp(y).
	\]
	The associated equivalence relation $\sim_s$ is defined by
	\[
	x \sim_s y \iff \supp(x) = \supp(y).
	\]
\end{defi}

\begin{rem} 
	In general the support-preorder on a finitely supported $M$-set $X$ admitting least finite supports is not necessarily $M$-equivariant; that is, the implication
		\[
	x \leq_s y \implies m x \leq_s m y
	\]
	need not hold for all $m \in M$ and $x, y \in X$ (see \cite[Example 3.1]{hosseinabadi2026support}). However, in certain cases, equivariance does hold (see the following proposition).
\end{rem}

\begin{prop}\label{prop:equivariance_equivalence}
	Let $X$ be a finitely supported $M$-set admitting least finite supports. 
	\begin{enumerate}
		\item If the support map $\supp: X \to \Pf(\D)$ is $M$-equivariant, then the support-preorder $\leq_s$ is $M$-equivariant.
		\item If $M$ is a group, then the support-preorder $\leq_s$ is $M$-equivariant.
	\end{enumerate}
\end{prop}

\begin{proof}
	(1) Assume the support map is $M$-equivariant. If $x \leq_s y$,  then $M$-equivariance and monotonicity of direct images give $\supp(mx)=m_*\supp(x)\subseteq m_*\supp(y)=\supp(my)$. So $m x \leq_s m y$. Thus $\leq_s$ is $M$-equivariant.
	
	(2)  Assume that $M$ is a group. We show that the support map $\supp$ is $M$-equivariant, i.e., $\supp(m x) = m \supp(x)$ for all $m \in M$ and $x \in X$; the result then follows from part (1).
	
By Theorem~\ref{theo:supp properties}(2), the set $m \supp(x)$ is a finite support of $m x$. Since $\supp(m x)$ is the \emph{least} support of $m x$, it is contained in any other support of $m x$, and hence
\[
\supp(m x) \subseteq m \supp(x). \tag{a}
\]
Applying the same argument to $m^{-1}$ and $m x$, we obtain
\[
\supp(x) = \supp(m^{-1} m x) \subseteq m^{-1} \supp(m x).
\]
Applying the action of $m$ to both sides yields
\[
m \supp(x) \subseteq \supp(m x). \tag{b}
\]
Combining (a) and (b), we get $\supp(m x) = m \supp(x)$. Hence the support map is $M$-equivariant, and by part (1), the support-preorder $\leq_s$ is $M$-equivariant. 
\end{proof}

\section{Ordered finitely supported $M$-Sets and Support Compatibility}
In this section, we study ordered finitely supported $M$-sets and their compatibility with the support structure.  From now on, we assume that every element of the $M$-sets under consideration admits a least finite support; this is guaranteed, for instance,  when $M$ satisfies FZIP, by Theorem~\ref{theo:least supp}.

\begin{defi}\label{def:ordered-nominal}
	An \emph{ordered finitely supported $M$-set} is a finitely supported $M$-set $X$ together with a partial order $\leq$ on $X$ that is \emph{$M$-equivariant} (or simply \emph{equivariant}); i.e.,
	\begin{equation}\label{eq:equivariant-order}
		\forall m \in M,\ \forall x,y \in X,\quad x \leq y \implies m x \leq m y.\tag{$\star$}
	\end{equation}
	We denote such a structure by $(X,\leq)$.
\end{defi}

\begin{exa}\label{Ex:ofs Mset}
	Let $M = \Permf(\D)$ be the group of finitary permutations of $\D$. The following are examples of ordered finitely supported $M$-sets:
	\begin{enumerate}
\sloppy	\item The set $\Pf(\D)$ of finite subsets of $\D$, with the direct-image action
$\pi A=~\{\pi(a)\mid a\in A\}$ of Example~\ref{exm:fs_Msets}(5), ordered by inclusion $\subseteq$. If $A \subseteq B$, then $\pi A \subseteq \pi B$, so the order is equivariant.
	\medskip
	
	\item Let $X = \D \cup \{\theta\}$ equipped with the
	action of Example~\ref{exm:fs_Msets}(1) on $\D$ and with $\pi\theta=\theta$. Define $x \leq y$ iff $x = \theta$ or $x = y$. Then the pair $(X,\leq)$ is an ordered finitely supported $M$-set.
		\medskip
		
	\item The pair $(\Pfs(\D),\subseteq)$, where $\Pfs(\D)$ is the set of finitely
	supported subsets of $\D$ (Example~\ref{exm:fs_Msets}(4)), with the
	direct-image action and ordered by inclusion. Equivariance of $\subseteq$
	follows as in item (1).
	\end{enumerate}
\end{exa}

\begin{prop}\label{prop:top element is zero}
	Let $(X,\leq)$ be an ordered finitely supported $M$-set admitting least finite
	supports, with $\Permf(\D)\subseteq M$. If $X$ has a greatest or a least
	element, then that element is fixed by $M$.
\end{prop}

\begin{proof}
	Let $t$ be the greatest element of $X$ and $\pi\in\Permf(\D)\subseteq M$. Then
	$\pi t=t$. Indeed, since $t$ is greatest, $\pi t\leq t$; applying $\pi^{-1}$
	gives $t\leq\pi^{-1}t$. Since $t$ is also greatest, $\pi^{-1}t\leq t$, so by
	antisymmetry $t=\pi^{-1}t$, and applying $\pi$ yields $t=\pi t$.
	
	It remains to show that $\supp(t)=\varnothing$. Suppose $d\in\supp(t)$, choose
	$d'\notin\supp(t)$, and let $\pi=(d\ d')$. Then $\supp(t)=\supp(\pi t)=\pi\supp(t)$. Since $d\in\supp(t)$ and $\pi\supp(t)$
	contains $\pi(d)=d'$, this forces $d'\in\supp(t)$, a contradiction. Hence
	$\supp(t)=\varnothing$, and Theorem~\ref{theo:supp properties}(3) gives the
	result. The case of a least element is analogous.
\end{proof}

\begin{defi}\label{def:closures}
	Let $(X,\leq)$ be an ordered finitely supported $M$-set and let $Y \subseteq X$. Define:
	\[
	Y_\downarrow = \{x \in X : x \leq y, \text{ for some } y \in Y\},
	\]
	\[
	Y^\uparrow = \{x \in X : y \leq x, \text{ for some } y \in Y\}.
	\]
	For the singleton set $\{x\}$, we write $x_\downarrow$ and $x^\uparrow$.
\end{defi}

It is worth noting that for any $M$-set $X$, the power set $\mathcal P(X)$ carries the direct-image action $mY=\{my:y\in Y\}$, and $\Pfs(X)$ denotes its finitely supported elements. By support transport, $\Pfs(X)$ is an $M$-subset
	of $\mathcal P(X)$. We assert least finite supports for elements of $\Pfs(X)$
	only when their existence follows from the hypotheses or is proved explicitly;
	FZIP guarantees their existence.

\begin{lem}\label{lem:supp y subseteq suop ydown}
Let $(X,\leq)$ be an ordered finitely supported $M$-set. Every finite support of $y_\downarrow$  supports $y$. In particular, if $y_\downarrow$ has a least finite support, then $\supp(y)\subseteq\supp(y_\downarrow)$.
\end{lem}

\begin{proof}
	Let
	$S$ be a finite support of $y_\downarrow$.
	We show that $S$ supports $y$.
	Let $m,n\in M$ satisfy
	$m|_{S}=n|_{S}$.
	Since $S$ supports $y_\downarrow$, we have
	$m(y_\downarrow)=n(y_\downarrow)$. 
	Since $y\in y_\downarrow$, it follows that
	$ my\in m(y_\downarrow)=n(y_\downarrow)$,
	and similarly,
	$ny\in n(y_\downarrow)=m(y_\downarrow)$.
	Hence there exist $t,z\in X$ such that
	$t\leq y,\quad z\leq y$,
	and
	$my=nt,\quad ny=mz$.
	Since the action of $M$ is order-preserving, we obtain
	$nt\leq ny,\quad mz\leq my$.
	Therefore, $my=nt\leq ny,\text{ and } ny=mz\leq my$,
	and hence
	$my=ny$.
	Thus every pair $m,n\in M$ satisfying
	$m|_{S}=n|_{S}$
	also satisfies
	$my=ny$.
	Therefore, $S$ supports $y$.
\end{proof}

\begin{defi}\label{def:lifting_properties}
	Let $(X,\leq)$ be an ordered finitely supported $M$-set. For each $m \in M$, let
	\[
	\lambda_m: X \to X, \qquad \lambda_m(x) = mx.
	\]
	We say that the action satisfies the \emph{Downset Lifting Property} (DLP) if for every $m \in M$ and $y \in X$, $\lambda_m(y_\downarrow) = (my)_\downarrow$; that is, the map $\lambda_m$ restricts to a surjection from $y_\downarrow$ onto $(my)_\downarrow$.
	
	Similarly, we say that the action satisfies the \emph{Upset Lifting Property} (ULP) if for every $m \in M$ and $y \in X$, $\lambda_m(y^\uparrow) = (my)^\uparrow$; that is, the map $\lambda_m$ restricts to a surjection from $y^\uparrow$ onto $(my)^\uparrow$.
\end{defi}
The two lifting properties from Definition~\ref{def:lifting_properties} are independent within the class of ordered finitely supported $M$-sets:
\[
\boxed{
	\mathrm{ULP}\not\Rightarrow\mathrm{DLP}
	\qquad\text{and}\qquad
	\mathrm{DLP}\not\Rightarrow\mathrm{ULP}.
}
\]
The following example illustrates this independence.

\begin{exa}\label{ex:independence}
	Let $M=\mathbf{Fin}$ be the monoid of finite renamings given in Example~\ref{exm:of_monoids}(2).
	
	\begin{enumerate}
	\sloppy	\item Consider the ordered finitely supported $M$-set $(\Pf(\D), \subseteq)$ from Example~\ref{Ex:ofs Mset}(1). Then $(\Pf(\D), \subseteq)$ satisfies DLP, but ULP fails.
		
		Indeed, for DLP, let $m \in M$, $A\in \Pf(\D)$,  and  $B \in (mA)_\downarrow$. Then, $B\subseteq mA$ and for each $b \in B$, there exists $a_b \in A$ such that $m(a_b) = b$. Let $C = \{a_b \mid b \in B\}$. Then $C \subseteq A$ and $mC = B$. Hence $C \leq A$ and $mC = B$, proving DLP.
		
		However, ULP fails. Let $a, b, d \in \D$ be distinct and choose $m \in M$ such that $m(a) = m(d) = b$ and $mx = x$ for all other $x \in \D$. Then $d \notin \operatorname{im}(m)$. Let $A = \{a\}$, so that $mA = \{b\}$. Consider $B = \{b, d\}$. Since $mA \subseteq B$, we have $B \in (mA)^\uparrow$. Suppose, for contradiction, that $\lambda_m(A^\uparrow) = (mA)^\uparrow$. Then there exists $C \in A^\uparrow$ such that $mC = B$. Since $C \in A^\uparrow$, we have $A \subseteq C$, and hence $a \in C$. But $mC = B$ implies that there exists $x \in C$ with $mx = d$, contradicting $d \notin \operatorname{im}(m)$.

	\sloppy	\item Consider the ordered finitely supported $M$-set $(\Pf(\D), \supseteq)$, equipped with the same action of $M$ as in part (1). This is the dual order of $(\Pf(\D), \subseteq~)$. Since DLP and ULP are dual notions, the previous item implies that $(\Pf(\D), \supseteq)$ satisfies ULP but fails DLP.
	\end{enumerate}
\end{exa}
\begin{lem}\label{lem:lifting}
	Let $(X,\leq)$ be an ordered finitely supported $M$-set, and let $Y \subseteq X$. Then for every $m \in M$,
	\begin{enumerate}
		\item if $X$ satisfies DLP, then $m(Y_\downarrow) = (mY)_\downarrow$.
		\item if $X$ satisfies ULP, then $m(Y^\uparrow) = (mY)^\uparrow$.
	\end{enumerate}
\end{lem}

\begin{proof}
	(1) The inclusion $m(Y_\downarrow) \subseteq (mY)_\downarrow$ follows from equivariance of the order. Conversely, if $z \in (mY)_\downarrow$, then $z \leq my$ for some $y \in Y$. By DLP, there exists $x \leq y$ with $mx = z$, so $z \in m(Y_\downarrow)$. Hence equality holds.
	
	(2) The proof is analogous, using ULP instead of DLP.
\end{proof}

\begin{cor}\label{cor:supp_lifting}
Let $(X,\leq)$ be an ordered finitely supported $M$-set and $Y\in\Pfs(X)$.
\begin{enumerate}
\item If $X$ satisfies DLP, every finite support of $Y$ supports $Y_\downarrow$.
\item If $X$ satisfies ULP, every finite support of $Y$ supports $Y^\uparrow$.
\end{enumerate}
In particular, $Y_\downarrow$ is finitely supported under DLP and $Y^\uparrow$
is finitely supported under ULP; and if the relevant least finite supports
exist, then $\supp(Y_\downarrow)\subseteq\supp(Y)$ and
$\supp(Y^\uparrow)\subseteq\supp(Y)$.
\end{cor}
\begin{proof}
Let $S$ be any finite support of $Y$ and  $m|_S=n|_S$. Then $mY=nY$. Under DLP, Lemma~\ref{lem:lifting}(1) gives $m(Y_\downarrow)=(mY)_\downarrow=(nY)_\downarrow=n(Y_\downarrow)$. Under ULP, Lemma~\ref{lem:lifting}(2) gives the analogous equality for $Y^\uparrow$. The
stated inclusions follow from the minimality of least supports, whenever those
exist.
\end{proof}

\begin{cor}
	If $X$ satisfies DLP, then every principal downset admits a least finite support
	and $\supp(y_\downarrow)=\supp(y)$. If $X$ satisfies ULP, then every principal
	upset admits a least finite support and $\supp(y^\uparrow)=\supp(y)$.
\end{cor}

\begin{proof}
	 The first assertion follows from Lemma~\ref{lem:supp y subseteq suop ydown} and Corollary~\ref{cor:supp_lifting}. The second follows analogously using the dual of Lemma~\ref{lem:supp y subseteq suop ydown} and Corollary~\ref{cor:supp_lifting}.
\end{proof}

\subsection{Support Compatibility}

We now define the two main compatibility conditions between the given order $\leq$ and the support-preorder $\leq_s$ in finitely supported $M$-sets admitting  least finite support.

\begin{defi}\label{def:compatibility}
	Let $(X,\leq)$ be an ordered finitely supported $M$-set admitting  least finite support. We say that ``$\leq$" is:
	\begin{enumerate}
		\item \emph{order-refines-support} (ORS) if for all $x,y \in X$,
		\[
		x \leq y \implies x \leq_s y;
		\]
		\item \emph{support-refines-order} (SRO) if for all $x,y \in X$,
		\[
		x \leq_s y \implies x \leq y.\]
	\end{enumerate}
If either condition holds, $(X,\leq)$ is \emph{support-compatible}; if both
hold, it is \emph{fully compatible}, i.e.\ $\leq$ and $\leq_s$ coincide.
In particular, full compatibility requires $\leq_s$ to be antisymmetric, which
holds when the support map is injective. Indeed, SRO alone forces the support
map to be injective, since equal supports yield inequalities in both directions;
thus injectivity is equivalent to antisymmetry of $\leq_s$, while full
compatibility additionally requires $\leq=\leq_s$.
\end{defi}

\begin{exa}\label{Ex:comparing_orders}
	Let $M = \Permf(\D)$. Consider the ordered finitely supported $M$-sets from Example~\ref{Ex:ofs Mset}.
	
	\begin{enumerate}
		\item For $(\Pf(\D), \subseteq)$, we have $\supp(A) = A$, so
		\[
		A \subseteq B \iff A \leq_s B.
		\]
Thus $\leq$ and $\leq_s$ coincide, so $(\Pf(\D), \subseteq)$ is fully compatible.
\medskip
		
		\item For $(\D\cup\{\theta\},\leq)$ with $x\leq y\iff x=\theta$ or $x=y$, one has
		$\supp(\theta)=\emptyset$ and $\supp(d)=\{d\}$, so $\leq$ coincides with
		$\leq_s$; hence the structure is fully compatible.

\medskip		
		
	\item For $(\Pfs(\D), \subseteq)$, neither ORS nor SRO holds. 
	ORS fails because if $A \subsetneq \D$ is cofinite, then $A \subseteq \D$ but $\supp(A) = \D \setminus A$  while $\supp(\D) = \varnothing$, so $A \nleq_s \D$. 
	SRO fails because for any $d \in \D$, we have $\supp(\D) = \varnothing \subseteq \{d\} = \supp(\{d\})$, so $\D \leq_s \{d\}$, but $\D \nsubseteq \{d\}$.
	\medskip
	
  \item Let $X = \D \cup \D^{(2)}$, where $\D^{(2)}$ is given in Example \ref{exm:fs_Msets}(3). Define a relation $\leq$ on $X$ by
	\[
	x \leq y
	\iff
	x = y
	\quad\text{or}\quad
	\bigl(x \in \D,\ y \in \D^{(2)},\ \supp(x) \cap \supp(y) = \varnothing\bigr).
	\]
	Then $(X, \leq)$ is an equivariant partially ordered set (straightforward to verify). Moreover, it satisfies neither SRO nor ORS. 
	
	Indeed, ORS fails since for distinct $a, b, c \in \D$, we have $c \leq (a,b)$, but $\supp(c) = \{c\} \nsubseteq \{a, b\} = \supp(a,b)$.
	
\sloppy	Also, SRO fails since for distinct $a, b \in \D$, we have $\supp(a) =~\{a\} \subseteq~\{a, b\} = \supp(a,b)$, 
	but $a \nleq (a,b)$, since $a \in \{a, b\}$. 
	\medskip
	
	\item Let $X = \D \cup \D^{(2)}$ be as above. Define a relation $\leq$ on $X$ by
	\[
	x \leq y
	\iff
	x = y
	\quad\text{or}\quad \supp(x) \subsetneq \supp(y).
	\]
\sloppy	Then $(X, \leq)$ is an  ordered finitely supported $M$-set satisfying ORS (straightforward to verify), but SRO fails. Indeed, SRO fails since for distinct $a, b \in \D$, we have $\supp(a,b) =~\{a, b\} \subseteq \{a, b\} = \supp(b, a)$. So, $(a,b) \leq_s (b,a)$, but $(a,b) \nleq (b,a)$. 
\medskip

\item Consider the equivariant subset
$X=\{A\subseteq\D:1\leq|A|\leq2\}$ of $\Pf(\D)$, and define a relation $\leq$
on $X$ by
\[
A\leq B\iff A=B\text{ or }|A|<|B|.
\]
Then $(X,\leq)$ is an ordered finitely supported $M$-set satisfying SRO
(straightforward to verify), but ORS fails.
	\end{enumerate}
\end{exa}

\begin{rem}\label{ors iff suppmap}
Let  $(X,\leq)$ be an ordered finitely supported $M$-set admitting least finite supports. Then $(X,\leq)$ satisfies ORS if and only if the support map $\supp : (X,\leq)\to (\Pf(\D),\subseteq)$
is order-preserving.
\end{rem}

\begin{thm}
Let $M=\Permf(\D)$. Then the only $M$-equivariant partial order on $\D^{(n)}$ is the
equality relation.
\end{thm}

\begin{proof}
Let $\leq$ be an $M$-equivariant partial order on $\D^{(n)}$, and suppose
$x\leq y$, where $x=(a_1,\ldots,a_n)$ and $y=(b_1,\ldots,b_n)$. Since the
$a_i$ are pairwise distinct and so are the $b_i$, the map $a_i\mapsto b_i$
extends to a finitary permutation $\pi\in\Permf(\D)$, and then $\pi x=y$.
Since $\pi$ has finite order, say $k$, $M$-equivariance of $\leq$ gives
\[
x\leq\pi(x)\leq\pi^2(x)\leq\cdots\leq\pi^{k-1}(x)\leq\pi^k(x)=x.
\]
By antisymmetry, $x=\pi(x)=y$. Hence $x\leq y$ implies $x=y$, so $\leq$ is the
equality relation.
\end{proof}

 \begin{cor}\label{cor:top-discrete}
Let $(X,\leq)$ be an ORS ordered finitely supported $M$-set with $\permfD\subseteq M$. If $X$ has the greatest element $\top$, then the $M$-action on $X$ is discrete.
\end{cor}
\begin{proof}
	By Proposition \ref{prop:top element is zero}, $\supp(\top) = \emptyset$. For any $x \in X$, $x \leq \top$, so ORS gives $\supp(x) \subseteq \supp(\top) = \varnothing$. Hence $\supp(x) = \varnothing$ for all $x$, so every element is fixed by Theorem~\ref{theo:supp properties}.  Thus the $M$-action on $X$ is discrete.
\end{proof}

\section{Properties of Support-Compatible Ordered Finitely Supported $M$-Sets}

In this section, we establish several fundamental properties of support-compatible ordered finitely supported $M$-sets.

\begin{lem}\label{lem: supp f x=suppx}
Let $(X,\leq_X)$ and $(Y,\leq_Y)$ be ordered finitely supported
$M$-sets, and let $f:X\to Y$ be an $M$-equivariant map.
\begin{enumerate}
	\item If $X$ satisfies SRO, where $M$ contains all transpositions of atoms, and
	$x\in X$ satisfies $\supp(f(x))\neq\varnothing$, then
	$\supp(x)=\supp(f(x))$.
	
	\item If $Y$ satisfies ORS and $f$ is order-preserving and support-preserving,
	then $X$ satisfies ORS.
	
	\item If $X$ satisfies SRO and $f$ is surjective, order-preserving and
	support-preserving, then $Y$ satisfies SRO.
\end{enumerate}
\end{lem}
\begin{proof}
\sloppy	(1)  Since, $f$ is $M$-equivariant,  by Lemma~\ref{lem:relation of supp and f}(2), we have $\supp(f(x)) \subseteq~\supp(x)$.
Hence,  $\supp(f(x)) \neq \varnothing$ implies $\supp(x) \neq \varnothing$. 	
		Now let $\supp\;(x)=\{d_1,d_2,\dots,d_k\}$.
		Since $\supp(f(x)) \subseteq \supp(x)$ and $\supp(f(x)) \neq \varnothing$, choose an element $d \in \supp(f(x))$.
		Then $d \in \supp(x)$. For every $d_i \in \supp(x)$ with $d_i \neq d$, we have
	$\supp\big((d_i\, d)x\big)=\supp(x)$. Therefore $	(d_i\, d)x \leq_s x$  and $x \leq_s (d_i\,d) x$.
		Since $(X,\leq_X)$ satisfies SRO, it follows that
	$(d_i\, d)x \leq_X x$  and $ x \leq_X (d_i\,d) x$. Since $\leq_X$ is partial order, we get that $x=(d_i\, d)x$ and so
  applying $f$ and using that $f$ is $M$-equivariant, we get $(d_i\, d) f(x)=f\big((d_i\, d)x\big)= f(x)$. Therefore, $\supp (d_i\,d) f(x)=\supp f(x)$.
  so in particular $d_i \in \supp(f(x))$.
 Hence $	\supp(x)\subseteq \supp(f(x)).$ 
		Combined with the reverse inclusion $\supp(f(x))\subseteq \supp(x)$, we conclude that
$\supp(f(x))=\supp(x).$
\medskip
 
(2)	Let $x_1,x_2\in X$ and assume that $x_1\leq_X x_2$.
	Since $f$ is order-preserving, we have
	$f(x_1)\leq_Y f(x_2)$.
	Because $Y$ satisfies the ORS property, it follows that
	\[
	\supp(f(x_1))
	\subseteq
	\supp(f(x_2)).
	\]
	Using the fact that $f$ preserves supports, we obtain
	\[
	\supp(x_1)
	=
	\supp(f(x_1))
	\subseteq
	\supp(f(x_2))
	=
	\supp(x_2).\]
	Therefore,
	\[
	x_1\leq_X x_2
	\Longrightarrow
	\supp(x_1)\subseteq
	\supp(x_2),
	\]
	and hence $X$ satisfies the ORS property.

(3) Suppose $\supp(y_1)\subseteq\supp(y_2)$. Choose $x_i$ with $f(x_i)=y_i$. Then $\supp(x_1)=\supp(y_1)\subseteq\supp(y_2)=\supp(x_2)$. By SRO, $x_1\leq x_2$, hence $y_1\leq y_2$. So, $Y$ satisfies the SRO property.
\end{proof}

\begin{cor}
	For fully compatible structures, $M$-equivariant maps are order-preserving if and only if they are support-preorder preserving.
\end{cor}

\begin{defi}\label{def:directed}
	An ordered finitely supported $M$-set $(X,\leq)$ is:
	\begin{enumerate}
		\item \emph{downward directed} if every finite subset of $X$ has a lower bound in $X$;
		\item \emph{upward directed} if every finite subset has an upper bound in $X$.
	\end{enumerate}
\end{defi}

\begin{thm}\label{thm:down_upward}
	\begin{enumerate}
		\item 	If the ordered finitely supported $M$-set $(X,\leq)$ satisfies SRO and contains a fixed element $\theta$, then $\theta$ is least and $X$ is downward directed.

		\medskip
		
		\item Let $(X,\leq)$ be an ordered finitely supported $M$-set satisfying SRO, where $M$ contains all transpositions. If $\{|\supp(x)| : x \in X\}$ is unbounded in $\mathbb{N}$, then $(X,\leq)$ is upward directed. 
	\end{enumerate}
\end{thm}

\begin{proof}
(1) If $\theta \in X$ is fixed, then $\supp(\theta)=\varnothing \subseteq \supp(x)$ for all $x \in X$, so $\theta \leq_s x$. By SRO, $\theta \leq x$, hence $X$ is downward directed. 
		\medskip
		
\sloppy (2) Let $F\subseteq X$ be finite and put $T=\bigcup_{x\in F}\supp(x)$. By
unboundedness, choose $y\in X$ with $|\supp(y)|\geq|T|$. Choose a subset
$S\subseteq\supp(y)$ with $|S|=|T|$ and extend a bijection $S\to T$ to a
finitary permutation $\pi\in M$. Then $T=\pi(S)\subseteq~\pi\supp(y)$. By
Proposition~\ref{prop:equivariance_equivalence}(2),
$\supp(\pi y)=\pi\supp(y)$. Hence
$\supp(x)\subseteq T\subseteq\supp(\pi y)$ for every $x\in F$, and SRO gives
$x\leq\pi y$. Thus $F$ has an upper bound, including when $F=\varnothing$.
		\qedhere
\end{proof}

\begin{thm}\label{the:upward_directed}
Let $(X,\leq)$ be a non-discrete ordered finitely supported $M$-set satisfying
ORS, where $M$ contains all transpositions of atoms.
		\begin{enumerate}
			\item If $(X,\leq)$  is downward directed, then $X$ has a fixed element.
			
		\item If $(X,\leq)$ is upward directed and contains an element with nonempty support, then $\{|\supp(x)|:x\in X\}$ is unbounded.
		 Consequently, under the same hypothesis on $M$, a nonempty fully compatible finitely supported ordered $M$-set is upward directed if and only if it is a singleton with trivial action or its support cardinalities are unbounded.
	\end{enumerate}
\end{thm}

\begin{proof}
\sloppy (1) Since $X$ is non-discrete, choose $x\in X$ with $\supp(x)\neq\varnothing$.
Since $\D$ is infinite and $\supp(x)$ is finite, choose a finitary permutation
$\pi$ with $\supp(x)\cap~\pi\supp(x)=\varnothing$; since $M$ contains all
transpositions, $\pi\in M$. A common lower bound $z$ of $x$ and $\pi x$ satisfies, by ORS,  $\supp(z)\subseteq\supp(x)\cap\supp(\pi x)=\varnothing$ . Thus $z$ is fixed.

(2) If the support cardinalities are bounded, they have a maximum $k>0$. Choose $x$ with $|\supp(x)|=k$ and a transposition $\pi$ interchanging an atom in $\supp(x)$ with a fresh atom. A common upper bound $z$ of $x$ and $\pi x$ satisfies $\supp(x)\cup\pi\supp(x)\subseteq\supp(z)$ by ORS, contradicting maximality because the union has cardinality $k+1$. 

For the final claim,  by Theorem~\ref{thm:down_upward}(2) in the unbounded case, if all supports are empty, SRO forces the nonempty set $X$ to be a singleton, which is upward directed.
\end{proof}

 \begin{cor}
 Under the same hypothesis on $M$, for a fully compatible ordered $M$-set $X$, the following are equivalent: 
 
 {\rm(1)} $X$ is downward directed; 
 
 {\rm(2)} $X$ contains a fixed element; 
 
 {\rm(3)} $X$ has a least element.
 \end{cor}

\begin{lem}\label{lem:supp down Y}
Let $(X,\leq)$ be an ordered finitely supported $M$-set satisfying ORS. If $Y\subseteq X$ is uniformly supported by a finite $S$, then $Y_\downarrow$ is also uniformly supported by $S$.
\end{lem}

\begin{proof}
Since $Y$ is uniformly supported by $S$, by Definition \ref{def:uniformly_supported}, we have $\operatorname{supp}(y) \subseteq S$ for all $y \in Y$, so $m|_S = n|_S$ implies $mY = nY$ for all $m, n \in M$. Let $m, n \in M$ with $m|_S = n|_S$. For each $t \in Y_\downarrow $, there exists $y \in Y$ with $t \leq y$. By ORS, $\supp(t) \subseteq \supp(y) \subseteq S$. Hence $m|_{\supp(t)}=n|_{\supp(t)}$. So, $mt=nt$ for every $t \in Y_\downarrow$. Therefore $m(Y_\downarrow) = n(Y_\downarrow)$, meaning $S$ supports $Y_\downarrow$. Also, for every $t \in Y_\downarrow$, $\supp(t) \subseteq S$, so $Y_\downarrow$ is uniformly supported by $S$.
\end{proof}

\begin{cor}\label{cor: supp down y}
Let $(X,\leq)$ be an ordered finitely supported $M$-set satisfying the ORS property. Then, for every $y\in X$,

{\rm(1)} $y_\downarrow$ is finitely supported.

{\rm(2)} $\supp(y_\downarrow)=\supp(y)$.
\end{cor}
\begin{proof}
	Let $y\in X$. By Lemma~\ref{lem:supp down Y}, the finite set $\supp(y)$
	supports $y_\downarrow$; hence $y_\downarrow$ is finitely supported. Moreover,
	every finite support of $y_\downarrow$ supports $y$ by
	Lemma~\ref{lem:supp y subseteq suop ydown}, and therefore contains $\supp(y)$.
	Taking the least finite support of $y_\downarrow$ gives
	$\supp(y)\subseteq\supp(y_\downarrow)$. The reverse inclusion follows from
	Lemma~\ref{lem:supp down Y}, since $\supp(y)$ supports $y_\downarrow$ and
	$\supp(y_\downarrow)$ is least. Hence
	$\supp(y_\downarrow)=\supp(y)$.
\end{proof}

\begin{rem}\label{rem:supp_up_down}
	Let $(X,\leq)$ be an ordered finitely supported $M$-set satisfying ORS. For every $y \in X$, the following hold:
	\begin{enumerate}
		\item $\supp(y) = \bigcap_{x \in y^\uparrow} \supp(x)$,
		\item $\supp(y) = \bigcup_{x \in y_\downarrow} \supp(x)$.
	\end{enumerate}
\end{rem}

\begin{proof}
	(1) Since $y \in y^\uparrow$, we have $\bigcap_{x \in y^\uparrow} \supp(x) \subseteq \supp(y)$. Conversely, if $x \in y^\uparrow$, then $y \leq x$, so by ORS, $\supp(y) \subseteq \supp(x)$. As this holds for all $x \in y^\uparrow$, we get $\supp(y) \subseteq \bigcap_{x \in y^\uparrow} \supp(x)$. Hence equality holds.
	
	(2) Since $y \in y_\downarrow$, it follows that $\supp(y) \subseteq \bigcup_{x \in y_\downarrow} \supp(x)$. Conversely, if $x \in y_\downarrow$, then $x \leq y$, so by ORS, $\supp(x) \subseteq \supp(y)$. As this holds for all $x \in y_\downarrow$, we get $\bigcup_{x \in y_\downarrow} \supp(x) \subseteq \supp(y)$. Hence equality holds.
\end{proof}

\section{Some Categorical Properties}
In this section we fix $M\leq \Sb$ and explore the categorical structure of ordered finitely supported $M$-sets admitting least support. Let $\mathbf{Po}(M\text{-}\mathbf{Set})_{\mathrm{fs}}$ denote the category whose objects are the ordered finitely supported $M$-sets admitting least support and whose morphisms are $M$-equivariant maps that are \emph{order-preserving} (or \emph{monotone}), i.e., $M$-equivariant maps $f: X \to Y$ satisfy
\[
x_1 \leq_X x_2 \implies f(x_1) \leq_Y f(x_2).
\]
We also consider the two full subcategories
$\mathbf{SCPo}^{\mathrm{ORS}}(M\text{-}\mathbf{Set})_{\mathrm{fs}}$
and
$\mathbf{SCPo}^{\mathrm{SRO}}(M\text{-}\mathbf{Set})_{\mathrm{fs}}$
of $\mathbf{Po}(M\text{-}\mathbf{Set})_{\mathrm{fs}}$, whose objects are the
ordered finitely supported $M$-sets satisfying ORS and SRO, respectively,
and whose morphisms are the same $M$-equivariant monotone maps.

We will show that $\mathbf{Po}(M\text{-}\mathbf{Set})_{\mathrm{fs}}$ and $\mathbf{SCPo}^{\mathrm{ORS}}(M\text{-}\mathbf{Set})_{\mathrm{fs}}$ have all finite limits, whereas $\mathbf{SCPo}^{\mathrm{SRO}}(M\text{-}\mathbf{Set})_{\mathrm{fs}}$ need not. Furthermore, we investigate monomorphisms and epimorphisms in these categories and finally construct an adjunction between finitely supported $M$-sets and ordered finitely supported $M$-sets satisfying SRO, obtained by restricting to support-preserving maps.

Since $M$-equivariant maps are not necessarily order-preserving (as the following example shows), restricting to order-preserving morphisms is essential.

\begin{exa}\label{ex:equivariant_not_order}
	Let $M = \Permf(\D)$, and let $X = (\Pf(\D), \subseteq)$ and $Y = (\Pf(\D), \supseteq)$ be equipped with the natural action of $M$ (i.e., $mA = \{m(a) \mid a \in A\}$). Define $f: \Pf(\D) \to \Pf(\D)$ by $f(A) = A$. Then $f$ is $M$-equivariant but not monotone.
\end{exa}

\begin{rem}\label{rem:SRO_injective}
Every object $X$ in	$\mathbf{SCPo}^{\mathrm{SRO}}(M\text{-\bf{Set}})_{\mathrm{fs}}$ satisfies the following:
	\begin{enumerate}
		\item the support map on $X$ is injective;
		\item $X$ has at most one fixed element;
		\item $\leq_s$ is a partial order.
	\end{enumerate}
\sloppy	Moreover, assume that $M$ contains all transpositions. Then, for any  $M$-equivariant map $f: Z \to X$ between objects in $\mathbf{SCPo}^{\mathrm{SRO}}(M\text{-\bf{Set}})_{\mathrm{fs}}$:
	\begin{enumerate}
		\setcounter{enumi}{3}
		\item if $X$ has no fixed element, then $\supp(f(z)) = \supp(z)$ for every $z \in Z$; 
    	\item if $X$ has no fixed element, then there exists at most one morphism from $Z$ to $X$;
		\item if $X$ has no fixed element, then $f$ preserves $\leq_s$;
		\item if $X$ has no fixed element, then any endomorphism $f: X \to X$ is the identity map;
    	\item if $X$ has a fixed element $\theta$ and $f$ is monotone, then $f^{-1}(\theta)$ is an equivariant downset. If $M$ is a group, this downset has empty support in the direct-image powerset.
	\end{enumerate}
\end{rem}
	
\begin{proof}
	(1) If $\supp(x_1) = \supp(x_2)$, then $x_1 \leq_s x_2$ and $x_2 \leq_s x_1$. By SRO, $x_1 \leq x_2$ and $x_2 \leq x_1$, so antisymmetry of $\leq$ gives $x_1 = x_2$.
	
	(2) All fixed elements have empty support, so injectivity of $\supp$ gives uniqueness.
	
	(3) Reflexivity and transitivity of $\leq_s$ are immediate from its definition. Antisymmetry follows from (1).
	
	(4) This follows by Lemma \ref{lem: supp f x=suppx}(1).
	
	(5) Suppose $f, g: Z \to X$ are two morphisms in $\mathbf{SCPo}^{\mathrm{SRO}}(M\text{-\bf{Set}})_{\mathrm{fs}}$. For every $z \in Z$, by (4), we have $\supp(f(z)) = \supp(z) = \supp(g(z))$. By (1), we get $f(z) = g(z)$, and hence $f = g$.
	
    (6) and (7) follow from (4) and (1).
   
\sloppy   (8) Let $\theta$ be a fixed point of $X$. Since $f$ is $M$-equivariant,
 $f^{-1}(\theta)$ is an equivariant subset of $Z$.
  To prove downset, let $z\leq z'$ and $z'\in f^{-1}(\theta)$. Then monotonicity of $f$
 gives $f(z)\leq f(z')=\theta$. Since $\supp(\theta)=\varnothing\subseteq\supp(f(z))$,
 SRO gives $\theta\leq f(z)$, so $f(z)=\theta$ and $z\in f^{-1}(\theta)$.
 
 If $M$ is a group, then $m f^{-1}(\theta)\subseteq f^{-1}(\theta)$ for every
 $m\in M$ by equivariance; applying $m^{-1}$ gives
 $f^{-1}(\theta)\subseteq m^{-1}f^{-1}(\theta)$, hence
 $m f^{-1}(\theta)=f^{-1}(\theta)$. Thus $\varnothing$ supports
 $f^{-1}(\theta)$.
\end{proof}

\subsection{Finite Limits}
\sloppy We show that $\mathbf{Po}(M\text{-}\mathbf{Set})_{\mathrm{fs}}$ and its subcategory $\mathbf{SCPo}^{\mathrm{ORS}}(M\text{-\bf{Set}})_{\mathrm{fs}}$ have all finite limits, whereas $\mathbf{SCPo}^{\mathrm{SRO}}(M\text{-}\mathbf{Set})_{\mathrm{fs}}$ need not. Recall that a category has all finite limits if and only if it has finite products and equalizers; see \cite{Adamek}.

\subsubsection*{\bf{Products}}

For finitely many finitely supported $M$-sets $X_1, \dots, X_n$, the product in the category of finitely supported $M$-sets is the Cartesian product (see \cite[Proposition 2.14]{pitts2013nominal}), namely $P =  \prod_{i=1}^{n} X_i$, 
where the support of an element is given by $\supp((x_1, \dots, x_n)) = \bigcup_{i=1}^n \supp(x_i)$, and the action is componentwise.  For $n=0$ the product is a singleton with trivial action, which is the terminal object.
To introduce the finite product in $\mathbf{Po}(M\text{-}\mathbf{Set})_{\mathrm{fs}}$ for a finite family $\{(X_i,\leq_i)\}_{i=1}^{n} $, we equip the Cartesian product with the componentwise order
\[
(x_1,\dots,x_n) \leq_P (y_1,\dots,y_n)\quad \Longleftrightarrow \quad x_i \leq_i y_i,\quad \text{ for all } i =1,\dots,n.
\]
\sloppy Since each $\leq_i$ is $M$-equivariant, so is $\leq_P$. In particular, if each $(X_i, \leq_i)$ satisfies ORS, then $P$ also satisfies ORS. Thus $P$, together with the canonical projections $\pi_i((x_j)_{j \in I}) = x_i$, is the product of the family in $\mathbf{Po}(M\text{-}\mathbf{Set})_{\mathrm{fs}}$ and $\mathbf{SCPo}^{\mathrm{ORS}}(M\text{-}\mathbf{Set})_{\mathrm{fs}}$.

However, products need not exist in $\mathbf{SCPo}^{\mathrm{SRO}}(M\text{-}\mathbf{Set})_{\mathrm{fs}}$, as the following example shows.

\begin{exa}\label{ex:no_product_SRO}
	Consider $M = \permfD$ and the equivariant subset
	\[
	X = \{ A \subseteq \D \mid |A| = 1 \} \cup \{\varnothing\}
	\]
	of the ordered finitely supported $M$-set $\Pf(\D)$ from Example~\ref{Ex:ofs Mset}(1), equipped with the natural action of $M$ and ordered by inclusion $\subseteq$. The empty set $\varnothing$ is a fixed element, i.e., $m\varnothing = \varnothing$ for all $m \in M$. Since $\supp(A) = A$ for every $A \in X$, the inclusion order coincides with the support-preorder $\leq_s$. Hence $X$ satisfies SRO, so it is an object of $\mathbf{SCPo}^{\mathrm{SRO}}(M\text{-\bf{Set}})_{\mathrm{fs}}$.
	
	We claim that the product of $X$ with itself does not exist in $\mathbf{SCPo}^{\mathrm{SRO}}(M\text{-\bf{Set}})_{\mathrm{fs}}$. To do so, suppose, for contradiction, that $P$ with morphisms $p_1, p_2: P \to X$ is a product of $X$ with itself. Let $z: X \to X$ be the constant map with value $\varnothing$. It is $M$-equivariant and order-preserving, hence a morphism. By the universal property of product, there exist morphisms $\langle \id, z \rangle, \langle z, \id \rangle: X \to P$ such that the following diagram commutes.
	\[\xymatrixrowsep{0.4cm}
	\xymatrix{ 
		X  & P \ar[l]_{p_1}\ar[r]^{p_2}& X  & X
		&  P \ar[l]_{p_1}\ar[r]^{p_2} &X \\
		& \underset{(*)}{X\ar[u]|-{\langle z,\id \rangle} \ar[ru]_{\id} \ar[lu]^{{z}}}&&& \underset{(**)}{X\ar[u]|-{\langle \id,z \rangle}\ar[ru]_{z} \ar[lu]^{{\id}}} &
	}
	\]
	
	So, for each $a \in \D$, by commutativity of $(*)$ and Lemma~\ref{lem:relation of supp and f}(2), we have
	\[
	\{a\} = \supp(\{a\}) = \supp(p_2(\langle z, \id \rangle(\{a\}))) \subseteq \supp(\langle z, \id \rangle(\{a\})) \subseteq \supp(\{a\}) = \{a\}.
	\]
	\sloppy	Hence $\supp(\langle z, \id \rangle(\{a\})) = \{a\}$. Similarly, using commutativity of $(**)$ and Lemma~\ref{lem:relation of supp and f}(2), we obtain $\supp(\langle \id, z \rangle(\{a\})) = \{a\}$. Since $P$ satisfies SRO, by Remark~\ref{rem:SRO_injective}(1), the support map is injective on $P$, so $\langle \id, z \rangle(\{a\}) = \langle z, \id \rangle(\{a\})$. Hence, by commutativity of diagrams $(*)$ and $(**)$,
	\[
	\varnothing = p_1(\langle z, \id \rangle(\{a\})) = p_1(\langle \id, z \rangle(\{a\})) = \{a\},
	\]
	which is a contradiction. Therefore, no product of $X$ with itself exists.
\end{exa}

In the following theorem we examine the conditions for the existence or
non-existence of the binary product in
$\mathbf{SCPo}^{\mathrm{SRO}}(M\text{-}\mathbf{Set})_{\mathrm{fs}}$ when $M=\permfD$.

\begin{thm}\label{thm:binary}
	Let $M=\permfD$ and $X,Y\in \mathbf{SCPo}^{\mathrm{SRO}}(M\text{-}\mathbf{Set})_{\mathrm{fs}}$.
	Then the following are all possibilities:
	\begin{enumerate}
		\item If $X$ or $Y$ is empty, the product is empty.
		
		\item If $X$ or $Y$ is a fixed singleton, the product is the other object.
		
		\item If neither $X$ nor $Y$ has a fixed element, their product exists and is
		\[
		P=\{(x,y)\mid \supp_X(x)=\supp_Y(y)\},
		\]
		with inherited componentwise action and order.
		
		\item If exactly one of $X$ and $Y$ has a fixed element, say $Y$, the product exists if and only if there are no $x\in X\setminus \mathrm{Fix}(X)$ and $y\in Y\setminus \mathrm{Fix}(Y)$ with $|\supp(x)|=|\supp(y)|$. When it exists it is $(X, \id_X, c)$, in which $c:X\to Y$ is  the constant map to $\theta_Y\in \mathrm{Fix}Y$.
		
		\item If both $X$ and $Y$ have a fixed element and both have nonfixed elements, their product does not exist.
	\end{enumerate}
\end{thm}
\begin{proof}
	(1) and (2) follow directly from the universal properties of the initial empty object and terminal singleton.
	
	(3) First, note that $P$ is an equivariant subset of $X\times Y$; each
	$(x,y)\in P$ has least support $\supp(x)=\supp(y)$, and the SRO condition on
	$P$ follows directly from that on $X$ and $Y$. Hence
	$P\in\mathbf{SCPo}^{\mathrm{SRO}}(M\text{-}\mathbf{Set})_{\mathrm{fs}}$.
	Also, for any cone $f:Z\to X$, $g:Z\to Y$, we have
	$\supp(f(z))=\supp(z)=\supp(g(z))$ by Lemma~\ref{lem: supp f x=suppx}(1),
	since neither $X$ nor $Y$ has a fixed element. Therefore the cone factors
	uniquely through $P$ via the induced pairing $(f,g):Z\to P$,  $z\mapsto (f(z),g(z))$, which is equivariant and monotone.
	
(4) Suppose first that $\mathrm{Fix}(Y)\neq\emptyset$ and that there are no
$x\in X\setminus\mathrm{Fix}(X)$ and $y\in Y\setminus\mathrm{Fix}(Y)$ with
$|\supp(x)|=|\supp(y)|$. Let $f:Z\to X$ and $g:Z\to Y$ be a cone. If
$z\in Z$ satisfies $g(z)\notin\mathrm{Fix}(Y)$, then
$\supp(g(z))=\supp(z)=\supp(f(z))$ by
Lemma~\ref{lem: supp f x=suppx}(1), contradicting the hypothesis. Hence
$g(z)=\theta_Y$ for every $z\in Z$, and $(X,\mathrm{id}_X,c)$ is the product,
where $c:Z\to Y$ is the constant map to $\theta_Y$.

\sloppypar Conversely, suppose a product $(P,p_1,p_2)$ exists and that there exist
$x\in~X\setminus~\mathrm{Fix}(X)$ and $y\in Y\setminus\mathrm{Fix}(Y)$ with
$|\supp(x)|=|\supp(y)|=k>0$. Let
$W=\{S\subseteq\mathbb{D}\mid |S|=k\}$ with the equality order. By the support
formula and permutation transitivity, there are equivariant maps $a:W\to X$
and $b:W\to Y$ sending each $S$ to the unique element of support $S$, by
Remark~\ref{rem:SRO_injective}(1); both are monotone since $W$ carries the
equality order. Consider the two cones $(W,a,b)$ and $(W,a,c)$, where $c$ is
constant at $\theta_Y$. If a product existed, their mediating maps
$u,v:W\to P$ would satisfy $\supp(p_1u(S))=S=\supp(p_1v(S))$. Since $P$ is
SRO, this forces $u(S)=v(S)$, contradicting the different second projections.

(5) Suppose a product $(P,p_1,p_2)$ exists. Applying the universal property to the
cones $(X,\id_X,c_Y)$ and $(Y,c_X,\id_Y)$ yields morphisms $u:X\to P$ and
$v:~Y\to P$, where $c_X$ and $c_Y$ are the constant maps to
$\theta_X\in\mathrm{Fix}(X)$ and $\theta_Y\in\mathrm{Fix}(Y)$, respectively.
By the projection argument, $u$ and $v$ preserve supports. Pick nonfixed
$x\in X\setminus\mathrm{Fix}(X)$ and $y\in Y\setminus\mathrm{Fix}(Y)$; by
permutation transitivity we may assume
$\supp(x)\subseteq\supp(y)$ or $\supp(y)\subseteq\supp(x)$. In the first case,
$\supp(u(x))\subseteq\supp(v(y))$, so $u(x)\leq_P v(y)$ since $P$ is SRO, and
applying $p_1$ gives $x\leq_X\theta_X$, contradicting $x\neq\theta_X$ and the
minimality of $\theta_X$; the second case is analogous, applying $p_2$. Hence
the product cannot exist.
\end{proof}

\subsubsection*{\bf{Equalizers}}
Let $f, g: X \to Y$ be morphisms in $\mathbf{Po}(M\text{-}\mathbf{Set})_{\mathrm{fs}}$. The equalizer of $f$ and $g$ is computed as in the underlying category of $M$-sets, i.e.,
\[
E = \operatorname{Eq}(f,g) = \{ x \in X \mid f(x) = g(x) \}.
\]
Since $f$ and $g$ are $M$-equivariant, $E$ is an $M$-subset of $X$. We equip $E$ with the order and action inherited from $X$. Then $E$ is an ordered finitely supported $M$-set. If $X$ satisfies SRO, then so does $E$. Indeed, if $\supp_E(x) \subseteq \supp_E(y)$, then $\supp_X(x) \subseteq \supp_X(y)$, and since $X$ satisfies SRO, $x \leq_X y$. It is also immediate that if $X$ satisfies ORS, then so does $E$. Indeed, since $E$ is an $M$-subset of $X$, supports computed in $E$ and in $X$ coincide, and $x \leq_E y$ implies $x \leq_X y$. Hence, if $X$ satisfies ORS, then $\supp_E(x)=\supp_X(x)\subseteq\supp_X(y)=\supp_E(y)$. Therefore, equalizers in $\mathbf{SCPo}^{\mathrm{SRO}}(M\text{-}\mathbf{Set})_{\mathrm{fs}}$ and in $\mathbf{SCPo}^{\mathrm{ORS}}(M\text{-}\mathbf{Set})_{\mathrm{fs}}$ are computed as in $\mathbf{Po}(M\text{-}\mathbf{Set})_{\mathrm{fs}}$.

Combining the existence of finite products and equalizers, we obtain the following:

\begin{thm} \label{thm:finite_limits}
	The categories $\mathrm{Po}(M\text{-Set})_{\mathrm{fs}}$ and $\mathrm{SCPo}^{\mathrm{ORS}}(M\text{-Set})_{\mathrm{fs}}$ have all finite limits. However, the category $\mathrm{SCPo}^{\mathrm{SRO}}(M\text{-Set})_{\mathrm{fs}}$ need not have binary products, even when $M=\operatorname{Perm}_f(D)$. 
\end{thm}

\subsection{Monics and Epics}
\begin{rem}\label{rem:kernel_pair_fs}
	Let $f: X \to Y$ be an $M$-equivariant monotone map between ordered finitely supported $M$-sets. The kernel pair of $f$, $\operatorname{Ker}(f) = \{(x_1, x_2) \in X \times X \mid f(x_1) = f(x_2)\}$, equipped with the componentwise order and action, is an ordered finitely supported $M$-set.
\end{rem}

\begin{thm}\label{thm:monics_ordered}
	In the category $\mathbf{Po}(M\text{-}\mathbf{Set})_{\mathrm{fs}}$ and its subcategory  $\mathbf{SCPo}^{\mathrm{ORS}}(M\text{-}\mathbf{Set})_{\mathrm{fs}}$, a morphism is monic if and only if it is injective.
\end{thm} 
\begin{proof}
	Injectivity implies monicity trivially. Conversely, if $f$ is not injective, the kernel pair $\operatorname{Ker}(f)$ yields two distinct projections $p_1, p_2: \operatorname{Ker}(f) \to X$ with $f \circ p_1 = f \circ p_2$, so $f$ is not monic.  In the ORS subcategory, the kernel pair of a morphism between ORS objects is again ORS, so the same argument applies.
\end{proof}
The preceding theorem relies on the existence of the kernel pair in the ambient category. In the subcategory $\mathbf{SCPo}^{\mathrm{SRO}}(M\text{-}\mathbf{Set})_{\mathrm{fs}}$, this equivalence fails, as the following example shows.

\begin{exa}\label{ex:monic_not_injective_ordered}
Consider $M =\Permf(\D)$ and the two equivariant subsets of the ordered finitely supported $M$-set $\Pf(\D)$:
\[
X = \{ A \subseteq \D \mid |A| = 1 \text{ or } |A| = 2 \}, 
\quad \text{and} \quad 
Y = \{ A \subseteq \D \mid |A| = 2 \} \cup \{\varnothing\},
\]
both equipped with the natural action of $M$ and ordered by inclusion. 

Define $f: X \to Y$ by
\[
f(A) = 
\begin{cases}
	\varnothing & \text{if } |A| = 1,\\
	A & \text{if } |A| = 2.
\end{cases}
\]
Then $f$ is $M$-equivariant and monotone, but it is not injective. However, by Remark~\ref{rem:SRO_injective}(5), there is at most one morphism from any object $Z$ to $X$ in $\mathbf{SCPo}^{\mathrm{SRO}}(M\text{-}\mathbf{Set})_{\mathrm{fs}}$. Consequently, there are no two distinct parallel morphisms $g_1, g_2: Z \to X$ with $f \circ g_1 = f \circ g_2$, so $f$ is monic in $\mathbf{SCPo}^{\mathrm{SRO}}(M\text{-}\mathbf{Set})_{\mathrm{fs}}$.
\end{exa}

\begin{thm}\label{the:monos in SRO}
Assume $M$ contains all finitary transpositions. For a morphism $f:X\to Y$ in $\mathbf{SCPo}^{\mathrm{SRO}}(M\text{-}\mathbf{Set})_{\mathrm{fs}}$, the following are equivalent:
\begin{enumerate}
\item $f$ is monic;
\item $X$ has no fixed element, or $f$ is injective.
\end{enumerate}
\end{thm}
\begin{proof}
	(1)$\Rightarrow$(2) We argue by contraposition. Suppose $X$ has a fixed
	element $\theta_X$ and $f$ is not injective. Note that
	$f(\theta_X)=\theta_Y$. Indeed, a fixed element has empty support, and by
	Lemma~\ref{lem:relation of supp and f}(2) the image of an element of empty support has
	empty support, hence is fixed. For any $y\in Y$ of nonempty support, every
	preimage of $y$ has the same support as $y$ by
	Lemma~\ref{lem: supp f x=suppx}(1), and SRO of $X$ gives at most one such
	preimage. Thus $f$ fails to be injective only in the fibre of $\theta_Y$. Set
	$K:=f^{-1}(\theta_Y)\subseteq X$; this is an equivariant subset containing
	$\theta_X$ and some $x\neq\theta_X$, and with the inherited order and action
	it is an SRO object with the same least supports as in $X$. The inclusion
	$i:K\hookrightarrow X$ and the constant map $c:K\to X$ at $\theta_X$ are
	distinct morphisms with $fi=fc$, so $f$ is not monic.
	
	(2)$\Rightarrow$(1) If $f$ is injective, it is trivially monic. If $X$ has no fixed element, Remark~\ref{rem:SRO_injective}(5) gives at most one morphism into $X$ from any
	object, so every morphism with domain $X$ is monic.
\end{proof}

\begin{thm}\label{thm:epics_ordered}
	In $\mathbf{Po}(M\text{-}\mathbf{Set})_{\mathrm{fs}}$ and its full subcategory $\mathbf{SCPo}^{\mathrm{ORS}}(M\text{-}\mathbf{Set})_{\mathrm{fs}}$, a morphism is epic if and only if it is surjective. 
\end{thm}
\begin{proof}
\sloppy Surjectivity implies epicity trivially. For the converse, suppose that $f:~X \to~Y$ is not surjective and put $Y'=Y\setminus\operatorname{Im} f\neq\varnothing$. We show that $f$ is not an epimorphism. Consider the set $Y\times\{1,2\}$ and define a relation $\sim$ on it by
\[
(y,i)\sim(z,j)
\iff
(y,i)=(z,j)
\ \text{or}\ 
\bigl(y=z\in\operatorname{Im} f\bigr).
\]
It is easy to check that $\sim$ is an equivalence relation on $Y\times\{1,2\}$. Now consider $Y_1=(Y\times\{1,2\})/{\sim}$.  For $y\in Y$ we have
\[
(y,1)/{\sim}=(y,2)/{\sim}
\iff
y\in\operatorname{Im} f.
\]
We equip $Y_1$ with the action defined by
\[
m\cdot\bigl((y,i)/{\sim}\bigr)=(my,i)/{\sim}.
\]
This is well defined. Indeed, if $(y,i)\sim(z,j)$, then either $(y,i)=(z,j)$, which is trivial, or $y=z\in\operatorname{Im} f$. In the latter case $my=mz\in\operatorname{Im} f$, because $\operatorname{Im} f$ is an $M$-subset of $Y$ (as $f$ is $M$-equivariant), so $(my,i)\sim(mz,j)$. Unitality and associativity are inherited from the action on $Y$.

We also equip $Y_1$ with the following order. For $(y,i)/{\sim},(z,j)/{\sim}\in Y_1$, define
\[
(y,i)/{\sim}\preceq_{Y_1}(z,j)/{\sim}
\iff
\begin{cases}
	i=j \ \text{and}\ y\le_Y z, & \text{(a)}\\[1mm]
	\exists\, w\in\operatorname{Im} f \ \text{with}\ y\le_Y w\le_Y z, & \text{(b)}.
\end{cases}
\]
A straightforward case analysis shows that $\preceq_{Y_1}$ is a partial order on $Y_1$. Reflexivity is immediate, transitivity follows from transitivity of $\le_Y$, and antisymmetry follows because if $y\le_Y w\le_Y z\le_Y y$ with $w\in\operatorname{Im} f$, then $y=z=w\in\operatorname{Im} f$, so the two classes coincide. 

\sloppy The relation $\preceq_{Y_1}$ is $M$-equivariant. Indeed, if (a) holds, then $i=j$ and $my\le_Y~ mz$, since $\le_Y$ is $M$-equivariant. If (b) holds with witness $w\in\operatorname{Im} f$, then $my\le_Y mw\le_Y mz$ and $mw\in\operatorname{Im} f$. In both cases $(my,i)/{\sim}\preceq_{Y_1}~(mz,j)/{\sim}$.
\sloppy Hence $(Y_1,\preceq_{Y_1})$ is an ordered $M$-set. It is finitely supported, since $\supp\bigl((y,i)/{\sim}\bigr)=~\supp(y)$ for every $(y,i)/{\sim}\in Y_1$. Moreover, if $Y$ satisfies ORS, then so does $Y_1$. Indeed, if  $[(y,i)]\preceq_{Y_1}[(z,j)]$, then $y\leq_Y z$. Consequently, $\supp((y,i)/{\sim}) =\supp(y) \subseteq\supp(z) =\supp((z,j)/{\sim})$. 

Now define $g_1,g_2: Y \to Y_1$ by $g_i(y)=(y,i)/{\sim}, \qquad i=1,2$.
Both maps are $M$-equivariant, since $
g_i(my)=(my,i)/{\sim}=m\cdot\bigl((y,i)/{\sim}\bigr)=m\cdot g_i(y)$,
and both are monotone, since $y\le_Y z$ gives $g_i(y)=(y,i)/{\sim}\preceq_{Y_1}(z,i)/{\sim}=g_i(z)$ 
by (a). 

Moreover, $g_1\neq g_2$, because for $y\in Y'$ the classes $(y,1)/{\sim}$ and $(y,2)/{\sim}$ are distinct. But $g_1\circ f=g_2\circ f$, because for every $x\in X$ the element $f(x)$ lies in $\operatorname{Im} f$, hence
\[
g_1(f(x))=(f(x),1)/{\sim}=(f(x),2)/{\sim}=g_2(f(x)).
\]
Therefore $f$ is not an epimorphism. This proves that epicity implies surjectivity, completing the proof.
\end{proof}

 \begin{exa}
In $\mathbf{SCPo}^{\mathrm{SRO}}(M\text{-}\mathbf{Set})_{\mathrm{fs}}$ an epimorphism need not be surjective. Let $M=\Permf(\D)$, $X=\{\{a\}\mid a\in\D\}$ and $Y=X\cup\{\varnothing\}$, both ordered by inclusion. The inclusion $j:X\hookrightarrow Y$ is epic in $\mathbf{SCPo}^{\mathrm{SRO}}(M\text{-}\mathbf{Set})_{\mathrm{fs}}$. Indeed, if parallel morphisms $g,h:Y\to Z$ agree on $X$, their values at $\varnothing$ are fixed elements of $Z$. By SRO, $Z$ has at most one fixed element, so $g(\varnothing)=h(\varnothing)$. Hence $g=h$, whereas $j$ is not surjective.
\end{exa}

\subsection{The Support Functor and its Adjoint} 
\sloppy In this subsection, we introduce the support functor $\Sigma: \mathbf{SCPo}^{\mathrm{SRO}}(M\text{-}\mathbf{Set})_{\mathrm{fs}}^{\mathrm{sp}} \to (M\text{-}\mathbf{Set})_{\mathrm{fs}}^{\mathrm{sp}}$, which extracts the support of each element, and show that it admits a left adjoint $\iota:~(M\text{-}\mathbf{Set})_{\mathrm{fs}}^{\mathrm{sp}} \to~\mathbf{SCPo}^{\mathrm{SRO}}(M\text{-}\mathbf{Set})_{\mathrm{fs}}^{\mathrm{sp}}$. This adjunction provides a precise sense in which the quotient $A/\sim_s$ is the free ordered $M$-set generated by a finitely supported $M$-set, provided we restrict the morphisms to support-preserving maps. 
	
	\begin{defi}\label{def:Sigma}
		Let $(X,\leq)$ be an ordered finitely supported $M$-set. Define
		\[	\Sigma(X) := \{\supp(x) \mid x \in X\}.\] 
	\end{defi}
	
	\begin{lem}\label{lem:Sigma_Mset}
		\sloppy	Let $(X,\leq)$ be an ordered finitely supported $M$-set satisfying SRO. Then $\Sigma(X)$, equipped with the action $\cdot:M \times \Sigma(X) \to \Sigma(X)$ defined by
		$(m, \supp(x)) \mapsto~m\cdot\supp(x)=\supp(mx)$,	for every $m \in M$ and $x \in X$, is a finitely supported $M$-set.
	\end{lem}
	
	\begin{proof}  
		The action is well-defined, since if $\supp(x) = \supp(y)$, then, by Remark~\ref{rem:SRO_injective}(1), $x = y$, so $mx = my$, and hence $\supp(mx) = \supp(my)$.
		Unitality and Associativity follow directly from the action of $M$ on $X$, since
		\[
		e \cdot \supp(x) = \supp(ex) = \supp(x), \text{ and }
		\]
		\[
		m \cdot (n  \cdot\supp(x)) = m \cdot \supp(nx) = \supp(m(nx)) = \supp((mn)x) = (mn) \cdot \supp(x),
		\]
		Finally, for any $\supp(x) \in \Sigma(X)$, the set $\supp(x)$ itself is a finite support of $\supp(x)$ in $\Sigma(X)$. Indeed, if $m,n\in M$ with $m|_{\supp(x)}= n|_{\supp(x)}$, then $m x = n x$, so $m \cdot \supp(x) = n \cdot \supp(x)$. Thus every element of $\Sigma(X)$ has a finite support, so $\Sigma(X)$ is a finitely supported $M$-set.
	\end{proof}
	
\begin{rem}\label{rem:Sigma(X)_is_ordered}
	If the support map $\supp_X: X \to \Pf(\D)$ (see Theorem~\ref{theo:supp properties}) is $M$-equivariant, then $(\Sigma(X), \subseteq)$ is an ordered finitely supported $M$-set. Indeed, by Proposition~\ref{prop:equivariance_equivalence}, the support-preorder $\leq_s$ on $X$ is $M$-equivariant. Since the inclusion order on $\Sigma(X)$ is induced by $\leq_s$ via the support map, it is also $M$-equivariant. 
\end{rem}
	
	\begin{prop}\label{prop:eta is a functor}
		Let $(X, \leq)$ be an ordered finitely supported $M$-set satisfying SRO. Then:
		\begin{enumerate}
			\item the map $\eta_X: X \to \Sigma(X)$ defined by $\eta_X(x) := \supp(x)$ is an $M$-equivariant bijection, i.e., an $M$-isomorphism.
			
			\sloppy	\item $\Sigma:\mathbf{SCPo}^{\mathrm{SRO}}(M\text{-}\mathbf{Set})_{\mathrm{fs}}\to (M\text{-\bf Set})_{\rm fs}$ is a functor, where for an $M$-equivariant monotone map $f: X \to Y$, we define $$\Sigma(f)(\supp(x)) := \supp(f(x)).$$
			
			\sloppy		\item The collection $(\eta_X)_{X \in \mathbf{SCPo}^{\mathrm{SRO}}(M\text{-}\mathbf{Set})_{\mathrm{fs}}}$ forms a natural transformation
			$\eta:~U \to~\Sigma$, where $U:\mathbf{SCPo}^{\mathrm{SRO}}(M\text{-}\mathbf{Set})_{\mathrm{fs}} \to (M\text{-\bf Set})_{\mathrm{fs}}$ is the forgetful functor. 
		\end{enumerate}
	\end{prop}
	
	\begin{proof}
		(1) For every $x\in X$ and $m\in M$, we have  \[\eta_X( m x)=\supp (m x)=m \cdot \supp(x)=m\cdot\eta_X(x),\]
	so $\eta_X$ is $M$-equivariant. Injectivity follows from Remark~\ref{rem:SRO_injective}(1), and surjectivity is clear. Hence $\eta_X$ is an $M$-isomorphism.
		
\sloppy	(2)	For any object $(X,\leq)$ in $\mathbf{SCPo}^{\mathrm{SRO}}(M\text{-\bf{Set}})_{\mathrm{fs}}$, Lemma~\ref{lem:Sigma_Mset} gives that $\Sigma(X)$ is a finitely supported $M$-set. For any $M$-equivariant monotone map $f: X \to~Y$ in $\mathbf{SCPo}^{\mathrm{SRO}}(M\text{-\bf{Set}})_{\mathrm{fs}}$, the map $\Sigma(f)$ is well-defined by Remark~\ref{rem:SRO_injective}(1), since injectivity of the support map on $X$ implies that $\supp(x) = \supp(x')$ forces $x = x'$, hence $\supp(f(x)) = \supp(f(x'))$.
	
		The map $\Sigma(f)$ is $M$-equivariant since for every $m \in M$ and $x \in X$,
		\[
		\begin{aligned}
			\Sigma(f)(m \cdot \supp(x))
			&= \Sigma(f)(\supp(mx)) && \text{(by definition of the action on } \Sigma(X) \text{)} \\
			&= \supp(f(mx)) && \text{(by definition of } \Sigma(f) \text{)} \\
			&= \supp(m f(x)) && \text{(since } f \text{ is } M \text{-equivariant)} \\
			&= m \cdot \supp(f(x)) && \text{(by definition of the action on } \Sigma(X) \text{)} \\
			&= m \cdot \Sigma(f)(\supp(x)) && \text{(by definition of } \Sigma(f)\text{).}
		\end{aligned}
		\]
To verify functoriality, we check that $\Sigma$ preserves identities and composition. For identities,
		\[
		\Sigma(\id_X)(\supp(x)) = \supp(\id_X(x)) = \supp(x)=\id_{\Sigma(X)}(\supp(x)).
		\]
		\sloppy For composable  $M$-equivariant monotone maps $f: X \to Y$ and $g:~Y \to~Z$,
		\[
		\begin{aligned}
			\Sigma(g \circ f)(\supp(x))
			&= \supp(g(f(x))) \\
			&= \Sigma(g)(\supp(f(x))) \\
			&= \Sigma(g)(\Sigma(f)(\supp(x))).
		\end{aligned}
		\]
		\medskip
		(3) For any $M$-equivariant monotone map $f: X \to Y$, the following diagram commutes.
	\[
	\xymatrix{
		X \ar[r]^{f} \ar[d]_{\eta_X} & Y \ar[d]^{\eta_Y} \\
		\Sigma(X) \ar[r]_{\Sigma(f)} & \Sigma(Y)
	}
	\]
		Indeed, for any $x \in X$,
		\[
		\Sigma(f)(\eta_X(x)) = \Sigma(f)(\supp(x)) = \supp(f(x)) = \eta_Y(f(x)).
		\]
		Thus $\eta$ is a natural transformation.
	\end{proof}

\begin{lem}\label{lem:quotient}
	Let $M\leq\Sb$ be a group, let $A$ be a finitely supported $M$-set admitting
	least support, and let $\sim_s$ be the equivalence relation of
	Definition~{\rm\ref{def:support-preorder}}. Define the action of $M$ on
	$A/{\sim_s}$ by $m(a/{\sim_s})=(ma)/{\sim_s}$. Then, with this action,
	$A/{\sim_s}$ is a finitely supported $M$-set admitting least support, and for
	every $a/{\sim_s}\in A/{\sim_s}$ we have
	$\supp_{A/\sim_s}(a/{\sim_s})=\supp_A(a)$.
\end{lem}
\begin{proof}
	First we show that the defined action is well-defined. Indeed, if $a\sim_s b$,
	then $\supp(a)=\supp(b)$, and since $\leq_s$ on $A$ is $M$-equivariant,
	\[
	\supp(ma)=m\supp(a)=m\supp(b)=\supp(mb),
	\]
	so $ma\sim_s mb$. Unitality and associativity are inherited from the action on
	$A$.
	
	Every class $a/{\sim_s}\in A/{\sim_s}$ has finite support, since by definition
	of the induced action on $A/{\sim_s}$ the set $\supp_A(a)$ supports
	$a/{\sim_s}$.
	
	We now show that $\supp_A(a)$ is the least finite support of $a/{\sim_s}$. Let
	$T$ be any finite support of $a/{\sim_s}$. If there exists some
	$d\in\supp_A(a)\setminus T$, put
	$R:=T\cup(\supp_A(a)\setminus\{d\})$. For $m,n\in M$ with $m|_R=n|_R$, we
	have $m|_T=n|_T$, hence $(ma)/{\sim_s}=(na)/{\sim_s}$ and therefore
	$\supp_A(ma)=m\supp_A(a)=n\supp_A(a)=\supp_A(na)$. We also have
	$m|_{\supp_A(a)\setminus\{d\}}=n|_{\supp_A(a)\setminus\{d\}}$. Since $m,n$ are
	injective, the remaining element in the common finite image must agree, i.e.
	\[
	\{m(d)\}=m\supp_A(a)\setminus m(\supp_A(a)\setminus\{d\})
	=n\supp_A(a)\setminus n(\supp_A(a)\setminus\{d\})=\{n(d)\}.
	\]
	Consequently $m|_{\supp_A(a)}=n|_{\supp_A(a)}$ and hence $ma=na$. Thus $R$ is
	a finite support of $a$. This contradicts the leastness of $\supp_A(a)$, since
	$d\in~\supp_A(a)\setminus~R$. Therefore $\supp_A(a)\subseteq T$ for every
	finite support $T$ of $a/{\sim_s}$. Hence
	$\supp_A(a)=~\supp_{A/\sim_s}(a/{\sim_s})$, which completes the proof.
\end{proof}

\begin{thm}\label{theo:iota_functor}
	\sloppy	Let $M$ be a group. Denote by $(M\text{-}\mathbf{Set})_{\mathrm{fs}}^{\mathrm{sp}}$ and $\mathbf{SCPo}^{\mathrm{SRO}}(M\text{-}\mathbf{Set})_{\mathrm{fs}}^{\mathrm{sp}}$ the subcategories of $(M\text{-}\mathbf{Set})_{\mathrm{fs}}$ and $\mathbf{SCPo}^{\mathrm{SRO}}(M\text{-}\mathbf{Set})_{\mathrm{fs}}$, respectively, whose morphisms are support-preserving. Then the assignment $\iota: (M\text{-}\mathbf{Set})_{\mathrm{fs}}^{\mathrm{sp}} \to~\mathbf{SCPo}^{\mathrm{SRO}}(M\text{-}\mathbf{Set})_{\mathrm{fs}}^{\mathrm{sp}}$, defined by $\iota(A) = (A/\!\!\sim_s, \leq_s)$ and $\iota(f)(\cl{a}) = \cl{f(a)}$, for objects $A$ and support-preserving maps $f: A \to B$, is a functor.
\end{thm}
\begin{proof}
By Lemma~\ref{lem:quotient}, $A/{\sim_s}$ is a finitely supported $M$-set
admitting least support, and by Definition~\ref{def:support-preorder} the
quotient $A/{\sim_s}$ carries the order $\leq_s$. Therefore
$\iota(A)=(A/{\sim_s},\leq_s)$ is an object of
$\mathbf{SCPo}(M\text{-}\mathbf{Set})_{\mathrm{fs}}$.
	
	Now let $f:A\to B$ be a support-preserving $M$-equivariant map. We show that $\iota(f)$ is a support-preserving $M$-equivariant map. If $a/{\sim_s}=b/{\sim_s}$, then $\supp(a)=\supp(b)$. Since $f$ preserves supports,
	\[
	\supp(f(a))=\supp(a)=\supp(b)=\supp(f(b)),
	\]
	hence $f(a)/{\sim_s}=f(b)/{\sim_s}$. Thus $\iota(f)$ is well defined. It is $M$-equivariant, because
	\[
	\begin{aligned}
		\iota(f)\bigl(m(a/{\sim_s})\bigr)
		&=\iota(f)\bigl((m a)/{\sim_s}\bigr)\\
		&=f(m a)/{\sim_s}
		=(m f(a))/{\sim_s}\\
		&=m(f(a)/{\sim_s})
		=m\iota(f)(a/{\sim_s}).
	\end{aligned}
	\]
	It is order-preserving. Indeed, if $a/{\sim_s}\leq_s b/{\sim_s}$, then $\supp(a)\subseteq\supp(b)$ by Definition~\ref{def:support-preorder}, so $\supp(f(a))=\supp(a)\subseteq\supp(b)=\supp(f(b))$, hence $f(a)/{\sim_s}\leq_s f(b)/{\sim_s}$. Furthermore, since $f$ is support-preserving,
	\[
	\supp\bigl(\iota(f)(a/{\sim_s})\bigr)
	=\supp\bigl(f(a)/{\sim_s}\bigr)
	=\supp(f(a))
	=\supp(a)
	=\supp(a/{\sim_s}),
	\]
	so $\iota(f)$ is support-preserving.
	
	Finally, $\iota(\id_A)=\id_{\iota(A)}$ and $\iota(g\circ f)=\iota(g)\circ\iota(f)$ follow directly from the definitions. Hence $\iota$ is a functor.
\end{proof}

\begin{rem}\label{rem:Sigma_restriction}
	The functor $\Sigma: \mathbf{SCPo}^{\mathrm{SRO}}(M\text{-}\mathbf{Set})_{\mathrm{fs}} \to (M\text{-}\mathbf{Set})_{\mathrm{fs}}$ restricts to a functor
$\Sigma: \mathbf{SCPo}^{\mathrm{SRO}}(M\text{-}\mathbf{Set})_{\mathrm{fs}}^{\mathrm{sp}} \to (M\text{-}\mathbf{Set})_{\mathrm{fs}}^{\mathrm{sp}}.$
\end{rem}

\begin{proof}
	By Proposition~\ref{prop:eta is a functor}(2), it suffices to show that for every support-preserving morphism $f:~X \to~Y$ in $\mathbf{SCPo}^{\mathrm{SRO}}(M\text{-}\mathbf{Set})_{\mathrm{fs}}$, the morphism $\Sigma(f): \Sigma(X) \to \Sigma(Y)$ also preserves supports. 
	
	For every $\supp(x) \in \Sigma(X)$, since $f$ preserves supports, we have
\[
\supp(\Sigma(f)(\supp(x))) = \supp(\supp(f(x))) = \supp(f(x)),\]
and since $ f$  preserves supports, $\supp(f(x)) = \supp(x) = \supp(\supp(x))$. Thus $\Sigma(f)$ preserves supports, and the restriction is well-defined.
\end{proof}
\begin{thm}\label{thm:Sigma_adjunction}
If $M$ is a group, then the restriction of the support functor $\Sigma$ to the subcategory of support-preserving morphisms, i.e., $\Sigma: \mathbf{SCPo}^{\mathrm{SRO}}(M\text{-}\mathbf{Set})_{\mathrm{fs}}^{\mathrm{sp}} \to (M\text{-}\mathbf{Set})_{\mathrm{fs}}^{\mathrm{sp}}$, is the right adjoint to the functor $\iota: (M\text{-}\mathbf{Set})_{\mathrm{fs}}^{\mathrm{sp}} \to \mathbf{SCPo}^{\mathrm{SRO}}(M\text{-}\mathbf{Set})_{\mathrm{fs}}^{\mathrm{sp}}$ given in Theorem~\ref{theo:iota_functor}.
\end{thm}
	\begin{proof}
		\sloppy For each $A \in (M\text{-\bf{Set}})_{\mathrm{fs}}^{\mathrm{sp}}$, define 	
		$\bar{\eta}_A: A \to \Sigma(\iota(A))$ to be $\bar{\eta}_A(a) =\supp(a/\!\!\sim_s~)= \supp(a)$. This is the composite of the natural $M$-equivariant map $A \twoheadrightarrow A/\!\!\sim_s$ with $\eta_{\iota(A)}$, where $\eta: U \to \Sigma$ is 
		from Proposition~\ref{prop:eta is a functor}(3). Thus $\bar{\eta}: \id_{(M\text{-\bf{Set}})_{\mathrm{fs}}^{\mathrm{sp}}} \to \Sigma \circ \iota$ is a natural transformation. Now  we prove that $\bar{\eta}$ is the unit of $\iota \dashv \Sigma$.   That is, for every object $A \in (M\text{-\bf{Set}})_{\mathrm{fs}}^{\mathrm{sp}}$ and every object $(X,\leq) \in \mathbf{SCPo}^{\mathrm{SRO}}(M\text{-\bf{Set}})_{\mathrm{fs}}$, and for every morphism $f: A \to \Sigma(X)$ in $(M\text{-\bf{Set}})_{\mathrm{fs}}^{\mathrm{sp}}$, there exists a unique morphism $\widehat{f}: \iota(A) \to X$ in $\mathbf{SCPo}^{\mathrm{SRO}}(M\text{-\bf{Set}})_{\mathrm{fs}}^{\mathrm{sp}}$ such that the following diagram commutes
		\[
		\xymatrix{
			A \ar[r]^-{\bar{\eta}_A} \ar[rd]_{f} & \Sigma(\iota(A)) \ar[d]^{\Sigma(\widehat{f})} & \iota(A)\ar@{.>}[d]^{\exists!\widehat{f}}\\
			& \Sigma(X) & X
		}
		\]
		i.e., $\Sigma(\widehat{f}) \circ \bar{\eta}_A = f$. 		
		Define $\widehat{f}: \iota(A) \to X$ by $\widehat{f}(a/\!\sim_s) = x$, where $x \in X$ is the unique element with $\supp(x) = f(a)$; uniqueness follows from Remark~\ref{rem:SRO_injective}(1) and the fact that $(X,\leq)$ satisfies SRO.
		
		We verify that $\widehat{f}$ is well-defined, $M$-equivariant,  monotone, and support-preserving. If $a/\!\sim_s = b/\!\sim_s$, then $\supp(a) = \supp(b)$. Since $f$ preserves supports, we have $$f(a) = \supp(f(a)) = \supp(a) = \supp(b) = \supp(f(b)) = f(b),$$ because $f(a) \in \Sigma(X)$ and for every $S \in \Sigma(X)$, $S = \supp(S)$. Hence $f(a) = f(b)$, and therefore $\widehat{f}(a/\!\sim_s) = \widehat{f}(b/\!\sim_s)$.
		
		For $M$-equivariance, let $m \in M$ and $a/\!\sim_s \in \iota(A)$. Then \[
		\begin{aligned}
			\widehat{f}(m \cdot (a/\!\!\sim_s))
			&= \widehat{f}((ma)/\!\!\sim_s) = x', 	\text{ where }\\
			\supp(x') = f(ma) &= m f(a) = m \supp(x) = \supp(mx);
		\end{aligned}
		\]
		\sloppy the last equality holds by Proposition~\ref{prop:equivariance_equivalence}. By SRO and Remark~\ref{rem:SRO_injective}(1), this implies $x'=~mx=~m \widehat{f}(a/\!\!\sim_s)$.
		
		For monotonicity, let $a/\!\!\sim_s \leq_s b/\!\!\sim_s$. Then $\supp(a) \subseteq \supp(b)$. Since $f$ preserves supports,
				\[
		\begin{aligned}
			\supp(\widehat{f}(a/\!\sim_s))
			&= f(a) = \supp(f(a)) = \supp(a) \\
			&\subseteq \supp(b) = \supp(f(b)) = \supp(\widehat{f}(b/\!\sim_s)).
		\end{aligned}
		\]
Thus $\widehat{f}(a/\!\sim_s) \leq_s \widehat{f}(b/\!\sim_s)$.	Since $X$ satisfies SRO, $\widehat{f}(a/\!\sim_s) \leq_X \widehat{f}(b/\!\sim_s)$. Thus $\widehat{f}$ is a morphism in $\mathbf{SCPo}^{\mathrm{SRO}}(M\text{-}\mathbf{Set})_{\mathrm{fs}}$.

Finally, we show that $\widehat{f}$ is support-preserving. For every $a/\!\!\sim_s \in \iota(A)$, we have
\[
	\begin{aligned}
		\supp(\widehat{f}(a/\!\!\sim_s)) 
		&= \supp(x) \qquad\  \text{(where } \supp(x) = f(a)\text{)} \\
		&= \supp(f(a))\quad \text{(since for every $S \in \Sigma(X)$, $S = \supp(S)$)}\\
		&=\supp(a)\qquad \ \text{(since $f$ is a support-preserving) }\\
		&=\supp(a/\!\!\sim_s) \ \  \text{(by the definition of the quotient).}
	\end{aligned}
	\]
Hence, $\widehat{f}$ preserves supports.
	
		Now we verify the commutativity of the diagram. For every $a \in A$,
		\[
		\Sigma(\widehat{f})(\bar{\eta}_A(a)) = \Sigma(\widehat{f})(\supp(a)) = \supp(\widehat{f}(a/\!\sim_s)) = f(a).
		\]
		Hence $\Sigma(\widehat{f}) \circ \bar{\eta}_A = f$.
		
		To prove uniqueness, suppose $g: \iota(A) \to X$ is another morphism such that $\Sigma(g) \circ \bar{\eta}_A = f$. Then for every $a \in A$,
		\[
		\supp(g(a/\!\sim_s)) = \Sigma(g)(\supp(a)) = \Sigma(g)(\bar{\eta}_A(a)) = f(a).
		\]
	 By the injectivity of the support map on $X$, which follows from Remark~\ref{rem:SRO_injective}(1), $g(a/\!\sim_s)$ is the unique element of $X$ with support $f(a)$, so $g = \widehat{f}$.
		
		Therefore, $\bar{\eta}$ is the unit of an adjunction, and hence $\Sigma$ is right adjoint to $\iota$.
	\end{proof}

\section{Conclusion}
In this paper, we introduced a general framework for ordered finitely supported
$M$-sets, where $M$ is a submonoid of the monoid $\mathbf{Sb}$ of finite
substitutions. We represented $\mathbf{Sb}$ as the submonoid $S_{a,b}$ of
finite renamings fixing two distinguished atoms
(Proposition~\ref{prop:S_ab}), showed that this representation preserves finite
supports and transports least finite supports
(Proposition~\ref{prop:transport-support}), and introduced the finite zigzag
interpolation property (FZIP), which is equivalent to the existence of least
finite supports for all finitely supported $M$-sets
(Definition~\ref{def:FIPz} and Theorem~\ref{the:least support=fzio}). By equipping these $M$-sets with an $M$-equivariant partial order, we studied its compatibility with the inherent
support-preorder $\leq_s$. Two natural compatibility conditions were
introduced and analyzed, namely \emph{order-refines-support} (ORS) and
\emph{support-refines-order} (SRO), as defined in
Definition~\ref{def:compatibility}. We demonstrated that these conditions
capture different degrees of coherence between the semantic ordering and the
syntactic ordering induced by name-dependence.

Our investigation yielded several fundamental results across different aspects
of the theory. We established the basic properties of ordered
$M$-sets, including the interaction between the order and the support structure
(Theorem~\ref{theo:supp properties}). In particular, we showed that the two
lifting properties, DLP and ULP, are independent
(Definition~\ref{def:lifting_properties} and Example~\ref{ex:independence}),
and that under the ORS condition the support of an element equals the support
of its principal downset (Corollary~\ref{cor: supp down y}). Section~4 further
developed the theory by studying support-compatible structures, proving
results on directedness (Theorem~\ref{thm:down_upward})---including a
characterization of upward directedness for nonempty fully compatible objects
when all transpositions are available, with the singleton case treated
separately (Theorem~\ref{the:upward_directed})---and the behavior of downsets
under ORS (Lemma~\ref{lem:supp down Y} and Corollary~\ref{cor: supp down y}).

From a categorical perspective, we showed in Theorem~\ref{thm:finite_limits}
that the category $\mathbf{Po}(M\text{-}\mathbf{Set})_{\mathrm{fs}}$ and its
ORS subcategory have all finite limits, whereas the SRO subcategory need not
have binary products (Example~\ref{ex:no_product_SRO} and
Theorem~\ref{thm:binary}). We also characterized monomorphisms and
epimorphisms in the ambient and ORS categories
(Theorems~\ref{thm:monics_ordered} and~\ref{thm:epics_ordered}), and showed
that both characterizations can fail in the SRO category
(Example~\ref{ex:monic_not_injective_ordered},
Theorem~\ref{the:monos in SRO}, and the example following
Theorem~\ref{thm:epics_ordered}). Finally, for groups and support-preserving
maps, we constructed the quotient $A/\sim_s$ (Lemma~\ref{lem:quotient}) and
the functor $\iota$ (Theorem~\ref{theo:iota_functor}), and proved that $\iota$
is left adjoint to the support functor $\Sigma$
(Theorem~\ref{thm:Sigma_adjunction}), providing a precise sense in which
$A/\sim_s$ is the free ordered $M$-set generated by a finitely supported
$M$-set.

Several directions for future research emerge from this work, including
characterizing the submonoids for which the SRO category is finitely complete,
extending the adjunction beyond groups, and investigating directed completeness
and applications to nominal domain theory and logic.

\bibliographystyle{alphaurl}
\bibliography{ref}
\end{document}